\documentclass[aps,prx,showpacs,preprintnumbers,superscriptaddress,twocolumn,nofootinbib]{revtex4-2}
\input{glyphtounicode}
\usepackage{amsmath,amssymb,amsthm}
\usepackage{bm}
\usepackage{tipa}
\usepackage{upgreek}
\usepackage{comment}
\usepackage{mathrsfs}
\usepackage{graphicx}
\usepackage{braket}
\usepackage{booktabs}
\usepackage{enumitem}
\usepackage{float}
\usepackage[normalem]{ulem}
\usepackage{color}
\usepackage{outlines}

\usepackage{hyperref}
\usepackage{microtype}
\hypersetup{colorlinks=true, linkcolor=red, filecolor=red, urlcolor=red, citecolor = red}

\usepackage[english]{babel}
\usepackage[dvipsnames]{xcolor}

\usepackage{relsize}

\newcommand{\expect}{\mathbb E}

\begin{document}

\title{Theory of scaling laws for lazy training dynamics of neural quantum states}

\author{Tevž Lotrič}
\affiliation{Rudolf Peierls Centre for Theoretical Physics, Parks Road, Oxford, OX1 3PU, UK}

\author{S. A. Parameswaran}
\affiliation{Rudolf Peierls Centre for Theoretical Physics, Parks Road, Oxford, OX1 3PU, UK}

\author{Akshat Pandey}
\affiliation{Rudolf Peierls Centre for Theoretical Physics, Parks Road, Oxford, OX1 3PU, UK}
\affiliation{All Souls College, Oxford, OX1 4AL, UK}

\begin{abstract}
    Large neural networks have been used as ansätze for ground states of quantum Hamiltonians, by optimising them with gradient descent on the variational energy. 
    However, little is known about the dynamics of how properties of ground states are learned as a function of training time.
    In the setting of ``lazy'' wide networks, we study problems where the training dynamics can be understood in detail,
    and demonstrate that the network converges to the ground state as a power law in training time. 
    This solvable reference allows us to build a picture of how neural networks learn quantum ground states for a variety of problems. 
\end{abstract}

\maketitle

\section{Introduction} 

Are variational wavefunctions all you need?  If historic triumphs in the theory of quantum many-body physics are to serve as a guide~\cite{BCS1957, Laughlin1983}, given a  Hamiltonian $H$, solving the variational optimisation problem
\begin{equation}\label{eq:variational}
    E_0 = \min_{\ket{\psi} \in \mathcal H} \frac{\bra{\psi} H \ket{\psi} }{\braket{\psi | \psi}}
\end{equation}
over a many-body Hilbert space $\mathcal{H}$ is the central task in the discovery and invention of quantum phases of matter. 

Since $\mathcal{H}$ is exponentially large in system size, we must  devise schemes that compress the relevant information about $\ket{\psi}$ into computationally tractable objects, and optimisation algorithms to efficiently steer said objects towards interesting corners of $\mathcal{H}$, most importantly towards ground states of interesting $H$, that is, approximate optimisers of Eq.~\eqref{eq:variational}.

Large (to wit, scalable) neural networks are clearly highly efficient at the intertwined tasks of fitting large  sets of data and learning features of the distributions that the data originated in. 
This success motivates using them for the task of  Eq.~\eqref{eq:variational} by parametrising $\ket{\psi}$ using a neural network: a neural quantum state (NQS). Since pioneering work of a decade ago~\cite{Carleo_2017}, NQS has developed into a burgeoning numerical technique.
Specifically, for the problem of finding good variational ground state wavefunctions, the method of Variational Monte Carlo (VMC) combined with NQS has been empirically productive; see Refs.~\cite{lange2024review,rigo2026nqs} for recent reviews.
\textit{Theoretical} understanding of whether, when, and how neural networks can efficiently learn quantum many-body ground states, however, is significantly underdeveloped. The present paper is a contribution to such a theory.

\begin{figure}[h!]
    \centering
\includegraphics[width=0.95\linewidth]{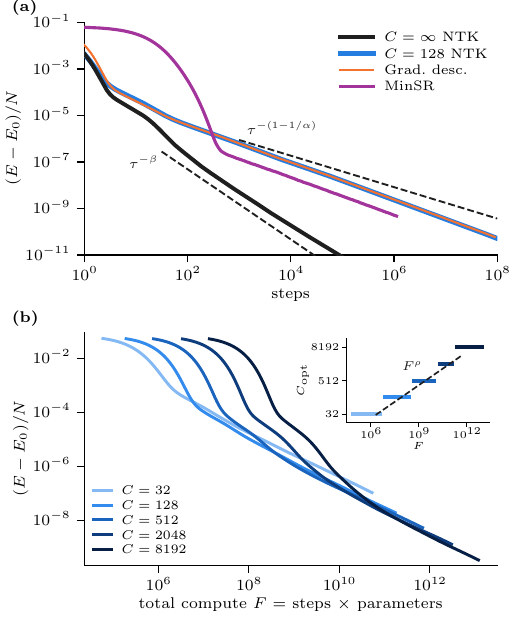}
    \caption{
    (a) Power-law convergence of NQS with a convolutional neural network architecture trained on the 1d transverse-field Ising model, Eq.~\eqref{eq:ising_chain_hamiltonian}, with $N = 16$ and $J = 0.5$. The power-law tails of the infinitely wide $C=\infty$ and finite-width $C=128$ NTK runs comprise our semi-analytically tractable reference points; dashed lines are predictions {$\sim\tau^{-\beta},~\tau^{-(1-1/\alpha)}$} with $\beta=1.5$ and $1-1/\alpha=0.7$ {for the infinite and finite-width kernels, respectively}. We use the NTK runs to understand behaviours of real networks, trained either by gradient descent or by stochastic reconfiguration (with batch size $B=256$ and regulator $\lambda=10^{-6}$). We argue that the appearance of a power-law tail converging to the ground state is a universal feature of training NQS with a high parameter count.
    (b) Understanding the power-law convergence allows us to build a picture of compute-optimal neural scaling laws, as shown for the NTK training dynamics. The inset shows the dependence of the best-performing width $C_\text{opt}$ on the compute $F$, consistent with a scaling law $C_\text{opt}\sim F^\rho$, with $\rho=\frac{\beta-(1-1/\alpha)}{\beta+1/\alpha}\approx 0.4$ predicted based on the slopes in (a).}
    \label{fig:title_fig}
\end{figure}

One may try, in the first instance, to follow approaches fruitfully taken to understand other variational methods such as matrix product states, and search for bounds on expressivity (the neural network's ability to represent a given state)~\cite{Verstraete2006}. This has proven to be more difficult with NQS~\cite{DengLiDasSarma2017, Paul2026}, in no small part due to NQS being a class of ansätze (given the many possible network architectures), rather than just one variational form. Crucially, expressivity bounds tend to constrain the learning \textit{dynamics} of NQS rather weakly. Given that neural networks are in principle universal function approximators, one might worry that the utility of large NQS may be more constrained by the ease or difficulty of training them, rather  than by their raw expressive power.

An alternative, espoused here, is to exploit techniques from the statistical study of machine learning~\cite{BartlettMontanariRakhlin2021}, and understand how these work when the function to be learned is a quantum many-body ground state.
A key insight is to consider mathematical objects that are well-behaved in  \textit{overparametrised} statistical learning regimes: these are commonplace in  ``usual'' modern machine learning tasks, but of questionable relevance \textit{a priori} to our problem, where the network size is typically much smaller than the Hilbert space dimension~\cite{bukov_learning_2021, Moss2026DoubleDescent}. We will see, however, that this approach lets us understand a great deal, in particular about universal \textit{scaling} aspects of the training dynamics of NQS.

Scaling laws are ubiquitous in machine learning: they refer to the performance of a neural network, as measured by a loss function, improving in a power law manner as a function of training time, dataset size, network size or total compute budget~\cite{kaplan2020scalinglawsneurallanguage, hoffmann2022trainingcomputeoptimallargelanguage}. 
They are valuable as guides for how one should optimally scale up neural networks to achieve the best performance possible given constraints on network size or total compute available. 
A recent development in NQS has been the empirical observation of scaling laws in Ref.~\cite{rende_scaling_2026}, where the performance of an NQS ansatz on lattice spin Hamiltonians (measured by the variance of the Hamiltonian, a proxy for the energy above the ground state) was seen to improve as a power law in the training compute, which was varied through the depth of the network. 
No picture is currently known of why scaling laws emerge in this setting, and, more generally, of which (state, architecture, optimiser) families should be expected to display what scaling laws.

Here, we study how NQS scaling laws emerge by taking an approach that is in consonance with insights in standard machine learning: namely, that we should focus on questions about training dynamics and its late-time asymptotics. A key feature in the NQS setting is that the answers are influenced by the physical properties of the system under study, in particular its phase structure.
We identify minimal models displaying power-law scaling behaviour in the convergence of the learned network to the ground state: specifically, for late training times $\tau$,  the excess variational energy $E$ above the ground state $E_0$ follows
\begin{equation}
    E(\tau) - E_0 \sim \tau^{-\nu}
\end{equation}
for some $\nu > 0$. 
Once the power-law convergence is understood for highly overparametrised networks, we are able to comment on scaling laws more generally.
We conjecture that in NQS learning with sufficiently large networks, one should universally expect power laws at late training times $\tau$, when questions such as, e.g., which phase of matter the wavefunction lies in have been settled, and all that remains are small corrections to the wavefunction which further improve the energy. 
(Since a key use-case of NQS is to obtain high-precision estimates of the energy to settle questions of competing orders, we expect that their computational cost will be dominated by this late-time energy optimisation regime.)

In particular, we find that a wide convolutional neural network in the ``lazy'' regime~\cite{Jacot2018, Chizat2019, misiakiewicz_six_2023}, learning via VMC stochastic gradient descent the ground state of a paramagnetic quantum Ising model, reproduces the scaling-law phenomena. 
The training dynamics in this limit is analytically tractable, allowing us to build a detailed picture of how neural scaling laws develop in the context of NQS.
This solvable limit also allows us to understand the intuitively confusing phenomenon of non-local networks being less efficient than local ones at learning ground states of local Hamiltonians.
The key conclusions generalise well to the Ising ferromagnet, to a critical state (a Luttinger liquid), and to some Hamiltonians with a sign problem,  as well as to optimisation with the commonly used ``Stochastic Reconfiguration'' method.  

Examples of empirically observed and theoretically understood NQS scaling laws in the quantum Ising chain are shown in Fig.~\ref{fig:title_fig}.

Aficionados of the machine learning literature will recognise antecedents of our work, most notably in the link between the spectrum of the neural tangent kernel and the scaling of learning curves~\cite{bordelon2025featurelearningimproveneural,bordelon2024dynamicalmodelneuralscaling,bordelon2022learningcurvessgdstructured,BordelonCanatarPehlevan2020}, from which we also adopt the treatment of finite width and batch size. Our setting differs in three respects. First, standard theories of neural scaling laws must typically \emph{postulate} a power-law structure in the data to be learned~\cite{CuiEtAl2022, MaloneyRobertsSully2022, bordelon2024dynamicalmodelneuralscaling, BahriEtAl2024, CagnettaRaventosGanguliWyart2026}. Here we instead derive how such a structure emerges for many-body ground states, even simple non-critical ones such as the Ising paramagnet. The same spectral language explains why one should learn the logarithm of the wavefunction and not the wavefunction itself. 
{Second, training must minimise the variational energy, which is estimated from configurations sampled from the network's own Born distribution and not from a fixed dataset with known targets; it is hence {\it a priori} distinct from the supervised regression problems for which the theory of scaling laws was developed.} Near the ground state, this can be recast in terms of a supervised loss function that is quadratic in the residuals, as is typical of many machine learning settings, but in a non-trivial metric fixed by the Hamiltonian and the ground state, which introduces a physically informed bottleneck with no counterpart in standard regression. Third, we clarify how stochastic reconfiguration, the NQS optimiser most used in practice, relates to stochastic gradient descent and to the kernel structure. Thus, far from being a direct transcription of known results, the NQS setting reveals new links between the physical structure of the ground state, the choice of network architecture and optimiser, and the resulting scaling laws, thereby providing a starting point for compute-optimal choices of both.

The remainder of this paper is laid out as follows. In Section~\ref{sect:nn_ntk_intro}, we review the procedure of variational Monte Carlo in the context of optimising NQS, and introduce neural tangent kernels (NTK) which are crucial for the learning theory. Section~\ref{sect:infinite_wide} is concerned with the idealised limit of infinitely wide networks, and contains the main theoretical substance of our work. In Section~\ref{sect:finite_width} we consider modifications necessary to apply the theory to more realistic networks, while remaining  in the tractable lazy regime. In Section~\ref{sect:real_networks} we numerically assess to what degree real NQS learning agrees with the lazy limit, and discuss what changes when advanced optimisation methods, such as SR, are used. Finally, in Section~\ref{sect:conclusions} we conclude by discussing the various new directions of research this analysis opens. The appendices demonstrate some of the known extensions of our Ising scaling law to other Hamiltonians. The code and data needed to reproduce all figures are available online~\cite{lazynqs_code}.

\section{Variational wavefunctions, Neural networks, and the tangent Kernel} \label{sect:nn_ntk_intro}
Given a many-body Hamiltonian $ H$, the task of variational methods is to formulate a family of wavefunctions  parametrised, say, by $p$ parameters $\{\ket {\psi_\theta}\}_{\theta\in\mathbb R^p}$, 
and to find the parameter values which minimise 
\begin{equation} \label{eq:energy_ev}
E_\theta=\frac{\braket{\psi_\theta |  H|\psi_\theta} }{\braket{\psi_\theta|\psi_\theta}}.
\end{equation}
Henceforth, we focus on systems with $N$ spin-$\frac12$ degrees of freedom, i.e. $\ket{\psi_\theta} \in (\mathbb{C}^2)^{\otimes N} \equiv \mathbb{C}^{2^N}$. 

The amplitudes of each $\ket{\psi_\theta}$ will be specified in the computational basis $\ket s$ (namely, a string $s \in \{\pm 1\}^N$ labelling the $Z$ eigenvalues of the spins in state $\ket{s}$ as $Z_i \ket{s} = s_i \ket{s}$ for $ i \in \{ 1, \dots, N\}$) as
\begin{equation} \label{eq:nn_to_state}
    \ket{\psi_\theta}= \sum_{s\in \{\pm 1\}^N} \exp[{f_\theta(s)}]\ket s,
\end{equation}
and the states in this family are generally not normalised. So far, this is standard in variational ground state methods, and the distinguishing feature of NQS is that the function $f_\theta(s)$ is given by a neural network. 
In our setting, a neural network is a function $f_\theta:~ \{\pm 1\}^N\rightarrow\mathbb C$ continuously parametrised by $\theta\in\mathbb R^p$, the trainable weights of the network.  Choosing the neural network to represent the logarithm of the wavefunction is common in practice, and we return to justify this choice in our theory later.

We begin our discussion by assuming for simplicity that $ H$ is sign-free in the computational basis, so the wavefunction amplitudes in said basis are real and positive; thus the network is $f_\theta:~ \{\pm 1\}^N\rightarrow\mathbb R$. We comment on complex wavefunctions in due course.

Optimising the neural network parameters to minimise $E_\theta$ is largely analogous to standard machine learning settings where one aims to train a neural network to minimise a loss function $\mathcal L_\theta$. This is most familiar in the setting of a ``supervised'' task, where $\mathcal L_\theta$ measures the mismatch between the network's output at parameters $\theta$, and known target values on a training dataset.
The present VMC setting differs from supervised learning in that there are neither targets nor a dataset: for any fixed bitstring $s$, the ground-state amplitude $\langle s|\psi_0\rangle$ is not given beforehand, and the configurations used for training are sampled from the network's own Born distribution, so that the amplitudes must be determined self-consistently by minimising Eq.~\eqref{eq:energy_ev}.
We will however observe, in Section~\ref{sect:infinite_wide}, that when the optimisation is near the ground state, the VMC learning problem can be well approximated by a type of supervised learning problem where the loss $\mathcal L^{(2)}_\theta$ is quadratic in the deviation of the neural network $f_\theta(s)$ from the ground-state log-amplitude $\log \braket{s|\psi_0}$. 

Since, modulo these subtleties, our problem is simply training a neural network to minimise  $\mathcal L_\theta=E_\theta$, optimisation algorithms standard in machine learning may be used to do so, with the most common being variations on gradient descent. 
We begin by focusing on pure and stochastic gradient descent, later extending our analysis to the stochastic reconfiguration (SR) method often used by practitioners.

In performing gradient descent on the energy expectation $E_\theta$, the weights $\theta$ are varied with training time $\tau$ as
\begin{equation} \label{eq:gd_param}
    \frac{d\theta_a}{d\tau}=-\frac12\frac{\partial E_\theta}{\partial \theta_a}=-\frac12\frac{\partial}{\partial\theta_a}\left[\frac{\sum_{ss'}e^{f_\theta(s)}H_{ss'}e^{f_\theta(s')}}{\sum_s e^{2f_\theta(s)}}\right].
\end{equation}
A natural question to ask is how the network's output, for a given input $s$, changes as we vary parameter $\theta_a$ (with $a \in \{1, \cdots, p\}$). To that end, we define the Jacobian of the network
\begin{equation} \label{eq:jacobian_features}
    J_{\theta;a}(s)=\frac{\partial f_\theta(s)}{\partial \theta_a}.
\end{equation}
One often refers to $J_{\theta;a}$ as a ``feature'' associated with parameter $\theta_a$, evaluated at parameter values $\theta\in\mathbb R^p$. We can now express 
\begin{equation}
    \frac{\partial}{\partial \theta_a}=\sum_s J_{\theta;a}(s)\frac{\partial}{\partial f_\theta(s)}.
\end{equation}
It follows that
\begin{align}
    \frac{df_\theta(s)}{d\tau}&=\sum_a J_{\theta;a}(s)\frac{d\theta_a}{d\tau}\\
    &=-\frac12\sum_{s'} \left[\sum_a J_{\theta;a}(s)J_{\theta;a}(s')\right]\frac{\partial E_\theta}{\partial f_\theta(s')} \nonumber \\
    &=: -\frac12\sum_{s'} K_\theta(s,s')\frac{\partial E_\theta}{\partial f_\theta(s')},
\end{align}
where the final line defines $K_\theta(s,s')$, the Neural Tangent Kernel (NTK), a  central object in this study. The NTK expresses how correlated the features associated with perturbing about $\theta$ are, for two different inputs $s, s'$.  

Defining further the ``centred local energy''
\begin{equation}
    \delta E_\theta(s')=\frac12\frac{\sum_{s}e^{2f_\theta(s)}}{e^{2f_\theta(s')}}\frac{\partial E_\theta}{\partial f_\theta(s')}=\sum_{s''}H_{s's''}\frac{e^{f_\theta(s'')}}{e^{f_\theta(s')}}-E_\theta \label{eq:local_energy_def},
\end{equation}
we can write 
\begin{equation} \label{eq:ntk_gradient_flow}
    \frac{df_\theta(s)}{d\tau} = -\sum_{s'}K_\theta(s,s')\mathbb P_\theta(s')~\delta E_\theta(s').
\end{equation}

In what we will refer to as \textit{stochastic} gradient descent dynamics, for each optimisation step we draw a sample $s'$ according to the Born rule from the current wavefunction, i.e. distributed according to $\mathbb P_\theta(s')\propto e^{2f_\theta(s')}$. For training on this sample $s'$, the neural network prediction is evolved as 
\begin{equation} \label{eq:sgd_kernel_step}
    f_\theta(s)\rightarrow f_\theta(s) - \eta K_\theta(s,s')~\delta E_\theta(s') ~~ \forall s
\end{equation}
with $\eta$, the learning rate, being a tunable parameter. This step is then repeated, implementing variational optimisation via Monte Carlo sampling---VMC, with an NQS. (In standard machine learning applications one replaces the Born-rule sampled gradient of VMC with an empirical estimate from the training data, which introduces stochasticity through sampling.)

Generally one expects that the NTK $K_\theta(s,s')$ will \textbf{(1)} depend on the weights $\theta$ in a complicated manner, and in particular that the kernel will vary across realisations of the randomly initialised $\theta$, and \textbf{(2)} evolve as the network is trained. 
However, \textbf{(1) }in the limit of an infinitely wide network, $K_\theta$ at initialisation can converge to a deterministic function, almost surely in the random initialisation, and \textbf{(2)} in the so-called ``lazy'' wide limit it is furthermore frozen as a function of  training time $\tau$. 
In this limit, which our analytical considerations will focus on, the training dynamics may be linearised in $f_\theta$ and only knowledge of the NTK at initialisation, $K:=K_\theta(\tau = 0)$,  
is needed to predict the behaviour of the network at all times using Eq.~\eqref{eq:sgd_kernel_step}. To make these points more precise, let us consider a particular network architecture.

\section{Learning Quantum States at infinite width} \label{sect:infinite_wide}

\subsection{Some generalities} \label{sub:mlp_ntk}

As discussed above, the central object in the study of lazy wide networks is the NTK, $K(s,s')$, at initialisation. 
Its form depends on the network architecture (i.e. neuron connectivity and activation functions) and the law of initial weights. The form of the NTK for wide networks, and properties of neural networks well-described by their NTK at initialisation have been studied extensively in machine learning, see Refs.~\cite{misiakiewicz_six_2023,bahri2024leshoucheslecturesdeep,yang_tensor_2020}. We begin this section with an introduction to some of the relevant concepts. Those familiar with the NTK literature may wish to either review this quickly or skip ahead to the next subsection.

We first consider a multi-layer perceptron (MLP) with $D$ hidden layers of width $C$ {(a sketch is provided in Fig.~\ref{fig:cnn_sketch}(a) of the Appendix)}: 
\begin{align}
{h}^{(1)}&=\sigma(W_1s/\sqrt{N}+b_1),\label{eq:mlp_def}\\
{h}^{(l)}&=\sigma\big(W_l\,{h}^{(l-1)}/\sqrt{C}+b_l\big)\quad l 
\in \{2,\ldots,D\} \nonumber
    \\
f_\theta(s)&={a}\cdot{h}^{(D)}/\sqrt{C},
   \nonumber 
\end{align}
where $W_1\in\mathbb R^{C\times N}, W_l\in \mathbb R^{C\times C}, b_l\in\mathbb R^C$ and $a\in\mathbb R^C$ together constitute  the vector of $p=(N+D+1)C+(D-1)C^2$ trainable weights $\theta$, $\sigma:\mathbb R\rightarrow\mathbb R$ is a nonlinear function (understood to be applied element-wise above), and $ h^{(l)}\in\mathbb R^C$ are activations of the neurons. At initialisation, we set all elements of the weight matrices to be independent standard Gaussian variables $(W_l)_{uv}, (b_l)_v,a_v\sim_{iid}\mathcal{N}(0,1)$. Note that, with these normalisations, the activations remain $\mathcal O(1)$ for large $N,C$, which is needed to be able to take the infinite-width limit $C\rightarrow\infty$. 

Recall that the NTK is the inner product of the feature vectors, i.e. Jacobians, between inputs $s$ and $s'$, $K(s,s')=\sum_a ({\partial f_\theta (s)}/{\partial \theta_a})({\partial f_\theta (s')}/{\partial \theta_a})$. 
To build intuition for this operator, consider the inner product of neuron activations in the first layer (ignoring the biases $b_1$ for simplicity), 
\begin{equation} \label{eq:first_layer_kernel}
\begin{split}
    \mathcal C^{(1)}(s,s')&=\frac1C  h^{(1)}(s)\cdot     h^{(1)}(s')\\
& \xrightarrow[{C \to \infty}]{{}} \expect \left[ \sigma( w \cdot s/\sqrt{N})\sigma( w \cdot s'/\sqrt{N})\right].
\end{split}
\end{equation}
For the second line, we used the law of large numbers to replace the sum over many independent neurons by a population average over $w_i\sim_{iid} \mathcal N(0,1)$. The key observation now is rotational invariance; due to the Gaussian initialisation, we have, for any rotation $O\in O(N)$, that $\mathcal C^{(1)}(Os,Os')=\mathcal C^{(1)}(s,s')$. One can see that in later layers $(l \geq 2)$, inner products between activations $ h^{(l)}$ and their gradients all respect this rotational invariance as well, from which it may be shown that the NTK does too. 
Finally using the fact that $s,s'$ are vectors of spin configurations, with $||s||^2=N$ fixed, it follows that the NTK can be written purely in terms of the inner product of its arguments: $K(Os,Os')=K(s,s') \,  ~\forall \, O \in O(N)$, in other words we may write 
\begin{equation} \label{eq:inner_prod_kernel} K(s,s')=\Upsilon\left(\frac{s\cdot s'}{N}\right),
\end{equation}
where $\Upsilon:[-1,1]\rightarrow\mathbb R$ is a continuous function, depending on the network architecture, the chosen nonlinearity $\sigma$, and the joint distribution of weights at initialisation, but independent of their realisation-specific values. 
We have thus established \textbf{(1)}, i.e. that $K_\theta$ can converge to a deterministic function. Before considering the implications of Eq.~\eqref{eq:inner_prod_kernel} for the learning dynamics, we turn to \textbf{(2)}, whether $K$ remains frozen in the learning dynamics.

To determine how much the kernel evolves under training, it is easiest to first consider the case of a single hidden layer, $D=1$, where $f_\theta(s)=C^{-1/2}\sum_{v=1}^C a_v \sigma(w_v\cdot s/\sqrt{N})$, with $(w_v)_{v=1}^C$ the rows of the weight matrix $W_1$. The Jacobian for variations in the weights  $\theta_a=W_{vi}$ is 
\begin{equation} \label{eq:weight_jacobian}
    J_{W_{vi}}(s)=\frac{\partial f_\theta(s)}{\partial W_{vi}}=\frac{a_vs_i}{\sqrt{NC}}\sigma'(w_v\cdot s/\sqrt{N})
\end{equation}
from which the rate of change is
\begin{equation} \label{eq:weight_changerate}
    \frac{dW_{vi}}{d\tau}= -\sum_{s}J_{W_{vi}}(s)\mathbb P_\theta(s)\delta E_\theta(s)\sim \frac{1}{\sqrt{C}},
\end{equation}
which vanishes as $C\to \infty$.

Note that despite the small change $\sim {C}^{-1/2}$ of $W_{vi}$, the output $f_\theta(s)$ changes by ${C}^{-1/2} \times C\times {C}^{-1/2}\sim 1$. To see this, observe that from the change in $W_{vi}$, each neuron activation $h^{(1)}_v(s)$ changes by $\sim C^{-1/2}$. Summing over the $C$ neurons and including the output normalisation $C^{-1/2}$ of Eq.~\eqref{eq:mlp_def} gives an $\mathcal O(1)$ change of $f_\theta$, which is equivalent to saying that the NTK is $\mathcal O(1)$. The kernel in Eq.~\eqref{eq:first_layer_kernel} however behaves differently: using Eq.~\eqref{eq:weight_jacobian},
\begin{equation} \label{eq:ntk_changerate}
\begin{split}
    \frac{d}{d\tau} \mathcal C^{(1)}(s,s')=\frac{1}{C}\sum_{v=1}^C \frac{d h^{(1)}_v(s)}{d\tau}h^{(1)}_v(s') + h^{(1)}_v(s)\frac{d h^{(1)}_v(s')}{d\tau} \\
    \sim \frac{1}{C}\sum_{v=1}^C \frac{a_v}{\sqrt{NC}}\left[\sigma(w_v\cdot s'/\sqrt{N})\sigma'(w_v\cdot s/\sqrt{N})+(s\leftrightarrow s') \right]
\end{split}
\end{equation}
We are summing over $C$ terms, where each term is ${C}^{-1/2}$. Due to the pre-factor $a_v\sim \mathcal N(0,1)$, this is effectively a sum of random terms, contributing $\sim C^{1/2}\times C^{-1/2} \sim 1$, allowing us to estimate $\frac{d}{d\tau}\mathcal C^{(1)}\sim 1/C$. An extension of this calculation reveals the same to be true for the full NTK, i.e. $dK/d\tau \sim 1/C$ \cite{dyer2019asymptoticswidenetworksfeynman,huang2019dynamicsdeepneuralnetworks,hanin2019finitedepthwidthcorrections}. For large width then, the dynamics of the NTK, $K$, are substantially slower than those of the network output, $f_\theta$, thereby justifying the frozen-kernel assumption at large width.

In fact from Eq.~\eqref{eq:weight_changerate} above, we see that each parameter only moves by a small amount $\sim 1/\sqrt{C}$ for wide networks, yet the network is able to fit a complicated function due to the fact that many parameters are being tuned. Fitting a function by changing the parameters $\theta$ by such a small amount is the reason these learning dynamics are commonly referred to as lazy. Furthermore, the approximation of constant NTK is equivalent to linearising the network in the parameters (though, it is worth emphasising, not in its inputs) around an initialisation $\theta_0$, i.e. $f_\theta(s)=f_{\theta_0}(s)+\sum_a (\theta_a-\theta_{0a}) J_{\theta_0;a}(s)$, which can be expected to work best when the weights do not move by a lot, i.e. $\theta-\theta_0\sim 1/\sqrt{C}$ \cite{Lee_2020}. Networks in this lazy limit are thus also referred to as ``linearised'' neural networks. Despite the linearisation, the networks are still highly expressive (able to represent any function) due to the large number of parameters resulting from large $C$.

With a frozen kernel in a lazy network, the evolution of $f(s)$ is linear in $K$ (Eq.~\eqref{eq:sgd_kernel_step}). Therefore it is insightful to consider the eigenspectrum of this inner product kernel.  For a configuration $s=(s_1,\ldots s_i,\ldots s_N)$, we define $\bar s_{(i)}=(s_1,\ldots, -s_i,\ldots, s_N)$ as the configuration with spin $i$ flipped. Then a consequence of Eq.~\eqref{eq:inner_prod_kernel} is that $K(\bar s_{(i)},\bar{s}'_{(i)})=K(s,s')$ $ \forall \, i$.  
Defining $ K=2^{-N}\sum_{s,s'}\ket{s}K(s,s')\bra{s'}$ as an operator, this translates to
\begin{equation}
    [ K,X_i]=0\quad \forall \, i, \label{eq:kernel_commutes}
\end{equation}
(where $X$ is an $x$ Pauli matrix). While we used Eq.~\eqref{eq:inner_prod_kernel} to derive this result, we note that Eq.~\eqref{eq:kernel_commutes} applies more generally. In particular, the same identity holds for multiple other architectures, including the convolutional neural networks, as we discuss in Sec.~\ref{sect:ising_pm}.
From this result, it follows that the eigenvectors of $K$ can be chosen as eigenstates of all $X_i$. Denoting as
\begin{equation}
    \ket \phi=\sum_s\ket s
\end{equation}
the state with $ X_i\ket\phi=\ket\phi~\forall \, i$, we can define
\begin{equation} \label{eq:walsh_hadamad}
    \ket{\phi_{i_1\cdots i_\ell}}=Z_{i_1}\cdots Z_{i_\ell}\ket\phi,
\end{equation}
 and these are all the eigenvectors of $ K$. 
 The functions $h_{i_1\cdots i_\ell}(s)=\braket{s|\phi_{i_1\cdots i_\ell}}$ are known as Walsh-Hadamard polynomials, and form a natural basis for the space of functions on the hypercube $\{\pm1\}^N$ \cite{yang_fine-grained_2020}.

While the above result on eigenvectors relies only on Eq. \eqref{eq:kernel_commutes},  for an inner product kernel (such as that of an MLP), we further have that the \textit{eigenvalue} of $\ket{\phi_{i_1\cdots i_\ell}}$  depends only on the order $\ell$. In particular, for large $N$,
\begin{equation} \label{eq:innerprod_ntk_eigenspectrum}
     K \ket{\phi_{i_1\cdots i_\ell}}=\frac{\Upsilon_\ell}{N^\ell}\ket{\phi_{i_1\cdots i_\ell}},
\end{equation}
where $\Upsilon_\ell = \left.{d^\ell \Upsilon(u)}/{du^\ell}\right|_{u=0}\geq 0$ depends on the kernel (Eq.~\eqref{eq:inner_prod_kernel}), and the positivity follows from the definition of $ K$ as the inner product of two vectors of gradients. 
The eigenspectrum of $K$ thus splits into degenerate levels, where at order $\ell$ we have ${N \choose \ell}\sim N^{\ell}/\ell!$ eigenvectors of eigenvalue $\sim N^{-\ell}$ (in what follows, we focus on $\ell$ of order one with respect to $N$ which is large). The functional form $\braket{s|\phi_{i_1\cdots i_\ell}}=s_{i_1}\cdots s_{i_\ell}$ is just an order-$\ell$ polynomial.  This leads us to the conclusion that inner product kernels (Eq.~\eqref{eq:inner_prod_kernel}) assign larger eigenvalues to low-order polynomials on the hypercube.

We now explore the implications of this spectral analysis for the dynamics of gradient descent. Decomposing $f_\theta(s)=\sum_k f_k h_k(s)$ into the Walsh-Hadamard basis (with $k=(i_1\cdots i_\ell)$ the label), we may transform Eq.~\eqref{eq:ntk_gradient_flow} to observe that ${df_k}/{d\tau}=-\omega_k F_k$ with $\omega_k$ the $k^{\rm th}$ eigenvalue of the kernel $ K \ket{\phi_k} = \omega_k \ket{\phi_k}$, and $F_k=\sum_{s} h_k(s)\mathbb P_\theta(s)\delta E_\theta(s)$ the Walsh-Hadamard transform of the force. 
The crucial observation is that the rate at which a mode $f_k$ is being learned is proportional to its eigenvalue under the NTK, $\omega_k$, making it natural to expect this mode to be learned around $\tau_k \sim 1/\omega_k$. 

The observations of the preceding paragraph apply rather generally, and will be used again later, but we now specialise  to inner product kernels for which the $\omega_k$ are as discussed in Eq.~\eqref{eq:innerprod_ntk_eigenspectrum}. This eigenspectrum reveals that a mode $h_{i_1\cdots i_\ell}(s)$, i.e. an order-$\ell$ polynomial, can be expected to be learned around time $\tau\sim N^\ell$ (ignoring the $\mathcal O(1)$ factor $\Upsilon_\ell$). 
Thus an inner-product kernel is  biased towards learning low-order polynomial approximations first, followed by higher orders. For supervised learning problems, the analogous results are established rigorously \cite{GhorbaniMeiMisiakiewiczMontanari2021}. 
For many spins, $N\gg1$, we can have the case where $N^\ell\ll \tau\ll N^{\ell+1}$ for some integer $\ell$, which implies that $\omega_\kappa\tau\gg1$ for $\kappa\leq \ell$ and $\omega_\kappa\tau\ll1$ for all $\kappa>\ell$. By such a $\tau$, the network has enough time to optimise the best order-$\ell$ approximation to the target, but is unable to do meaningful learning in any higher-order modes.

Having reviewed how lazy networks learn, we return to wavefunctions as in Eq.~\eqref{eq:nn_to_state}, where we emphasise that the neural network represents the logarithm of $\braket{s|\psi_0}$ rather than the wavefunction directly. 
After a training time $\tau \sim N$, we can expect to have learned $f_\theta(s)=\sum_i \mathfrak h_is_i$, which leads to
\begin{equation} \label{eq:product_state}
    \ket{\psi}=\sum_{s}e^{\mathfrak{h}\cdot s}\ket{s}=\bigotimes_{i}\left(e^{\mathfrak h_i}\ket{+1}_i+e^{-\mathfrak h_i}\ket{-1}_i\right),
\end{equation}
i.e. the network learns the best  positive product state. 
Extending the training time to $\tau\sim N^2$ allows the MLP NTK to learn quadratic polynomials, giving a state  of the form
\begin{equation}
\braket{s|\psi}=\prod_{i<j}e^{\mathfrak J_{ij}s_is_j}\prod_i e^{\mathfrak h_i s_i},
\end{equation}
a Jastrow-type ansatz. Extending the training time to higher powers of $N$ extends this to various generalised Jastrow forms.

This is to be contrasted with attempting to learn $\braket{s|\psi_0}$ directly (removing the exponential in Eq.~\eqref{eq:nn_to_state}), where even a trivial product state of the form Eq.~\eqref{eq:product_state} involves Walsh modes of all orders $\ell$~\cite{döschl2026interpretabilityneuralquantumstates}, including orders comparable to $N$, meaning that the (lazy) training time for a product state would be exponential in $N$. 
While modelling NQS as an NTK  learning $\braket{s|\psi_0}$ either in a supervised manner or variationally would lead to linear training dynamics \cite{luo_infinite_2023,kol-namer_neural_2024}, 
the inability of this setup to capture even uncorrelated states makes it too simplistic to capture the behaviour of true NQS. 
In what follows, we observe that modelling NQS as an NTK learning $\log\braket{s|\psi_0}$ can be remarkably accurate for some models and architectures.

\subsection{The all-to-all Ising model} \label{sub:allallising}
Matching the all-to-all structure of the MLP (and indeed of inner-product kernels generally), a natural physics problem to study is the all-to-all (mean-field) transverse field Ising model,
\begin{equation} \label{eq:all_all_ising}
     H = -\sum_{i=1}^N X_i -\frac{J}{2N}\left(\sum_{i=1}^N Z_i\right)^2.
\end{equation}
Due to the permutation symmetry of the spins in this Hamiltonian, the ground state $\ket{\psi_0}$ has components (in the computational basis which is diagonal in $Z_i$) that depend on $s$ only through the total magnetisation $\mu=\sum_as_a/\sqrt{N}$, that is $\braket{s|\psi_0} = \psi_0(\mu)$.

We now consider the ground state in the paramagnetic phase ($J < 1$) where $\mu$ appears as a natural object in perturbation theory. 
At $J=0$, the ground state  has $\psi(s)=1~\forall s$. In the limit $N\rightarrow\infty$, the ground states for any $J<1$ are adiabatically connected to the $J=0$ ground state. The true $J<1$ ground state may be written as a perturbative series,
\begin{equation} \label{eq:allall_logpsi_series}
    \log\psi_0(\mu) = \sum_{k\geq 1}\frac{\mu^{2k}}{N^{k-1}}\sum_{\ell \geq0}a_{k \ell }N^{-\ell},
\end{equation}
with the coefficients $a_{k\ell}$ depending on $J$. Only even powers of $\mu$ appear due to the global $\mathbb Z_2$ symmetry of the Ising model. 

\begin{figure}
    \centering
\includegraphics[width=0.98\linewidth]{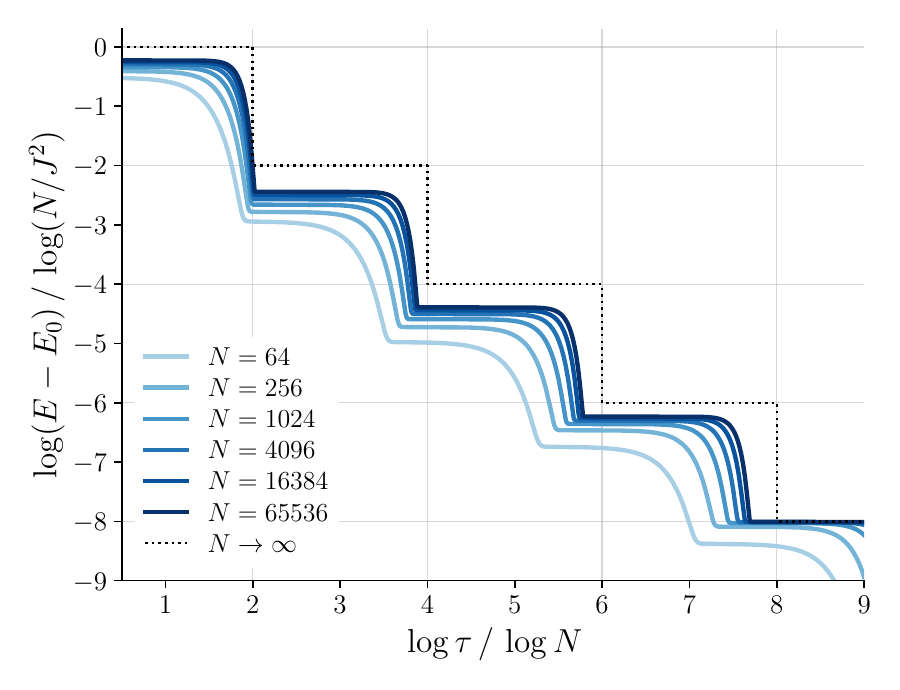}
    \caption{ Learning dynamics of a lazy MLP network on the all-to-all Ising model at $J=0.5$. Blue lines show numerically simulated gradient flow dynamics with a frozen NTK, using an inner-product kernel of the form in Eq.~\eqref{eq:inner_prod_kernel} with $\Upsilon(u)=\exp(u)$. 
    For large $N$, the observed numerical learning curves approach the analytical staircase expectation, and we observe that coarse-graining over the steps gives a power-law convergence, $E-E_0\sim \tau^{-1}$.}
    \label{fig:allallstaircase}
\end{figure}

Crucially, Eq.~\eqref{eq:allall_logpsi_series} shows that once $\log\psi(\mu)$ has been learned to order $\mu^{2\ell}$, the residual,  $\log\psi - \log \psi_0$, is $\mathcal O(N^{-\ell})$, from which it is natural to expect $\Delta E^{(2\ell)}=E^{(2\ell)}-E_0=\mathcal O(N^{-2\ell})$\, under the assumption that the energy error is quadratic in the residual (which we justify in Appendix~\ref{app:allall} and Sec.~\ref{sub:quadratic_loss}). 
Indeed, as we also show in Appendix~\ref{app:allall}, for the Hamiltonian of  Eq.~\eqref{eq:all_all_ising}, among variational wavefunctions whose logarithms are order-$2\ell$ polynomials, the minimal achievable energy  above the true ground state is given by
\begin{equation} \label{eq:allall_plateaus}
    \Delta E^{(2\ell)} \sim \begin{cases}
        J^{4\ell+2}N^{-2\ell} ~&J\ll 1\\
        \left[(1-J)^{3/2}N\right]^{-2\ell}~&1-J\ll 1
    \end{cases}.
\end{equation}
As long as $N(1-J)^{3/2}\gg 1$ (i.e. if we are outside the finite-size critical window), the energies converge exponentially in $\ell$. We expect the MLP NTK to achieve the best order-$2\ell$ polynomial in training time $\tau\sim N^{2\ell}$, from which it follows that
\begin{equation} \label{eq:ntk_mlp_dynamics}
    \frac{\log \left[E(\tau)-E_0\right]}{\log N} = - 2\left\lfloor\frac12\frac{\log \tau}{\log N}\right\rfloor + \mathcal O(1/\log N).
\end{equation}
The resulting ``staircase'' is shown in Fig.~\ref{fig:allallstaircase}, where we also compare to the dynamics of inner product kernels 
on systems of a finite number $N$ of spins. In particular, we numerically run the dynamics Eq.~\eqref{eq:ntk_gradient_flow} with $K_\theta$ replaced by an inner-product kernel, Eq.~\eqref{eq:inner_prod_kernel}. The spin permutation symmetry of the model allows us to replace the sum over $2^N$ configurations $s$ with one over $N+1$ distinct values of $\sum_a s_a$, allowing us to simulate the dynamics exactly with no stochastic approximations even for large $N$.
Clearly, if we coarse-grain over the steps (i.e. ignore the floor function), we have
\begin{equation}\label{eq:first_scaling_law}
    E(\tau)-E_0\sim \tau^{-1},
\end{equation}
 our first example of a scaling law for training dynamics---a polynomial rather than an exponential convergence to the eventual ground state. The first finite-$N$ correction to the exponent in Eq.~\eqref{eq:first_scaling_law} is $\mathcal O(1/\log N)$, thus the approach to asymptotics is somewhat slow.

\subsection{Failure of inner-product kernels for local models}

A natural next question is whether a similar result can be found for other physically relevant Hamiltonians, in particular ones with a sense of spatial locality. A first natural candidate would be the one-dimensional transverse field Ising model (TFIM) on a finite chain,
\begin{equation}\label{eq:ising_chain_hamiltonian}
     H = -\sum_{i=1}^N  X_i - J\sum_{i=1}^{N-1} Z_i  Z_{i+1} -JZ_1,
\end{equation}
where the final pinning term $-JZ_1$ is a boundary condition which chooses one of the symmetry-broken states in the ordered phase $J>1$. For $J\ll1$, we may organise a perturbative expansion in the form
\begin{equation}
\log\psi(s)=\sum_{\ell\geq1}\sum_{i_1<\cdots<i_{\ell}}c_{i_1\cdots i_{\ell}}s_{i_1}\cdots s_{i_{\ell}},
\end{equation}
and again, by  times $\tau\sim N^{\ell}$, we can expect to have learned the best approximation attainable without using $c_{i_1\cdots i_{k}}$ for $k>\ell$. 

In the Ising chain however, the energy at this order is $\Delta E^{(\ell)}\sim J^{3\ell}$, with no suppression with the system size $N$. This leads, at any fixed large $N$, to the staircase pattern of Fig.~\ref{fig:allallstaircase}, but the vertical steps are only $\log 1/J$ (not proportional to $\log N$), which means that we expect an effective power law 
\begin{equation}
    E(\tau)-E_0\sim \tau^{-c\log J^{-1}/\log N}
\end{equation}
slowing with $N$ and approaching very slow dynamics for large systems. 
Naively, one may have thought that access to spatially non-local updates from the MLP's gradient descent steps would permit \textit{fast} relaxation to the ground state, but we wish to emphasise that this guess is mistaken.

Indeed, the reason for the failure of the MLP  to learn the ground state of a 1d model can be traced back to the difference in the spatial locality structures between the network and the Hamiltonian. 
Note, for instance, that quadratic polynomials $s_is_{i+r}$ with $r \gg 1$ have large MLP NTK eigenvalues and take up significant weight in the spectrum, yet they matter little for the wavefunction when $r$ is large compared to the correlation length. 
An NTK which prioritises higher-order local terms over lower order non-local ones could thus perform better on this task. A convolutional neural network (CNN) is an example of an architecture with a locality bias, and we now show that it does the job.

\subsection{Spatially local networks} \label{sect:ising_pm}

A convolutional neural network (a locally connected network) modifies the architecture Eq.~\eqref{eq:mlp_def} by assigning a spatial position $r$ to each neuron, and increasing the importance of nearby neurons in its input. Each hidden layer now has $NC$ neurons, with a set of $C$ channels at each spatial location. The vector $ h^{(l)}_r\in\mathbb R^C$ denotes the neuron activations in layer $l$ and at position $r$, and we have 
\begin{equation} \label{eq:cnn_layer}
\begin{split}
    h^{(1)}_r &= \sigma\left(\sum_{r'}\sqrt{T_{rr'}}{W_{1,rr'} s_{r'}+b_{1,r}}\right)\\
    h^{(l)}_r &= \sigma\left(\sum_{r'}\sqrt{T_{rr'}}{W_{l,rr'}  h^{(l-1)}_{r'}}/{\sqrt{C}+b_{l,r}} \right)\\
    f_\theta(s)&=\sum_r a_r \cdot h_r^{(D)}/\sqrt{NC},
\end{split}
\end{equation}
with (initially random Gaussian) weights  $W_{1,rr'}\in\mathbb R^{C}$, $W_{l,rr'}\in \mathbb R^{C\times C},b_{l,r}\in \mathbb R^C$, and $a_r\in\mathbb R^C$. We use $D=3$ hidden layers for all numerical calculations and $\sigma(u)=\cos(u)$ for the activation function. Since the Hamiltonian Eq.~\eqref{eq:ising_chain_hamiltonian} is not translationally invariant, we do not impose any translational invariance on the weights $W_{l,rr'}$. Readers may find the illustration in Fig.~\ref{fig:cnn_sketch} of the Appendix useful for visualising Eq.~\eqref{eq:cnn_layer} and understanding how it differs from an MLP. Note that for large $C$ (for $C\geq512$ and all widths in Fig.~\ref{fig:title_fig}(b)), we initialise the matrices $W_{l,rr'}$ as block-diagonal, connecting the channels only in groups of $k=32$, see Sec.~\ref{sub:compute_scaling}.

The crucial new ingredient is $T_{rr'}$, which is a matrix of hyper-parameters specifying the locality structure, with $\sum_{r'}T_{rr'}=1$. For problems in one dimension, a $T_{rr'}$ exponentially decaying with the separation $|r-r'|$ may be natural, i.e. 
\begin{equation} \label{eq:cnn_exp_filter_form}
    T_{rr'}=\tanh(1/2w)e^{-|r-r'|/w}
\end{equation}
for a convolutional filter lengthscale $w$. Aiming to probe networks with a clear locality bias even on small systems, we choose $w=0.6$ for our numerical calculations in the following sections.

The NTK resulting from architectures incorporating locality via Eq.~\eqref{eq:cnn_layer} is not of the inner product form in Eq.~\eqref{eq:inner_prod_kernel}, but it can be shown that (1) at large width $C$ the NTK still tends to an initialisation-independent value, (2) the rate of change of the NTK is still $1/C$ and (3) that the commutation relation Eq.~\eqref{eq:kernel_commutes}, which is less stringent than full rotational invariance, still holds for a CNN. 
From (3) we deduce that the eigenvectors of a CNN's NTK are the same polynomials on the hypercube $\ket{\phi_{i_1\cdots i_\ell}}$ (defined in Eq.~\eqref{eq:walsh_hadamad}) as for an MLP, but the eigenvalues can now depend on the spatial separations between the flipped spins, not just on the number $\ell$ of them.
Assuming the ordering $i_1<\cdots<i_\ell$, we can expect that $ K\ket{\phi_{i_1\cdots i_\ell}}=\omega_{i_1\cdots i_\ell}\ket {\phi_{i_1\cdots i_\ell}}$ with the rate behaving roughly as
\begin{equation} \label{eq:cnn_rates}
    \omega_{i_1\cdots i_\ell} \sim \frac{\gamma^{\ell-1}}{N}e^{-\gamma|i_1-i_\ell|},
\end{equation}
where $\gamma= 1/w$ is the inverse locality scale of the NTK. To understand Eq.~\eqref{eq:cnn_rates}, consider first the non-local limit $w\sim N$, $\gamma\sim \mathcal O(1/N)$, which assigns an eigenvalue $\sim N^{-\ell}$ to an $\ell$-th order polynomial, reproducing the MLP eigenspectrum. As $\gamma$ is increased, Eq.~\eqref{eq:cnn_rates} assigns larger rates to those polynomials of a given order (i.e. given $\ell$) which have a smaller spread $|i_1 - i_\ell|$, and for $\gamma \sim \mathcal O(1)$ when the network is truly local, it becomes preferable to learn higher-order local polynomials over lower order non-local ones. This form of a CNN's NTK is justified in Appendix~\ref{app:cnn_ntk}. The rough form Eq.~\eqref{eq:cnn_rates} can in fact be expected for multiple architectures with an inductive bias towards locality -- for example, the Vision Transformer in Ref.~\cite{rende_scaling_2026} may show a roughly similar NTK spectrum, albeit the architecture there introduces multiple lengthscales $\gamma$.

A natural target for a local network is the quantum Ising chain, Eq.~\eqref{eq:ising_chain_hamiltonian}, and we again focus on the paramagnetic phase $J<1$. 
At $J=0$, the ground state is $\ket \psi = \sum_{s}\ket s$, i.e. a neural network $f_\theta(s)=0~\forall s$. 
The ground state can generally be written as
\begin{equation} \label{eq:ising_expansion_form}
    \log \braket{s|\psi_0}=\sum_\ell \sum_{i_1<\cdots<i_\ell} c_{i_1\cdots i_\ell} s_{i_1}\cdots s_{i_\ell}.
\end{equation}
For $J<1$, the $c$'s are coefficients of a connected-cluster expansion of the logarithm \cite{datta2003expansionsquasiparticlestatesspin}. (We note that truncations of similar expansions have recently been shown to track the accuracy of trained restricted Boltzmann machines~\cite{CortesRBMBasis2026}.)
{The leading contribution to $c_{i_1\cdots i_\ell}$ comes from the smallest connected cluster of bonds $JZ_iZ_{i+1}$ on the interaction graph whose odd-multiplicity endpoints are exactly $i_1,\ldots,i_\ell$. (The explicitly $\mathbb Z_2$-breaking boundary term in Eq.~\eqref{eq:ising_chain_hamiltonian} means that $JZ_1$ counts as a bond in this expansion, but for $J<1$, the boundary condition does not change the qualitative behaviour.) From this, it follows (Appendix~\ref{app:ising_series}) that}
\begin{equation} \label{eq:1d_ising_perturbation_series}
    |c_{i_1\cdots i_\ell}| \leq J^{\,|i_\ell-i_1|+\ell/2-1}.
\end{equation}
The key observation is the similarity between the CNN NTK rates in Eq.~\eqref{eq:cnn_rates} and the Ising perturbative expansion in Eq.~\eqref{eq:1d_ising_perturbation_series}. 

For a first rough argument that exhibits a power law in training dynamics, choose $\gamma$ to be the solution of $\gamma = e^{-\gamma/2}$, such that the rate of Eq.~\eqref{eq:cnn_rates} depends on the cluster only through the combination $|i_1-i_\ell|+\ell/2$ that appears in  Eq.~\eqref{eq:1d_ising_perturbation_series}. 
Then, by training time $\tau$, we can expect all modes with $\omega_{i_1\cdots i_\ell}\tau\gtrsim1$ to be learned, which corresponds to $|i_1-i_\ell|+\ell/2 \lesssim \gamma^{-1} \log\tau$. At this time, we expect the largest residual is $\lesssim J^{\gamma^{-1}\log\tau}\sim \tau^{-\gamma^{-1}\log (1/J)}$. 
The energy deviation from the ground state is controlled by this residual, and should therefore also be a power of $\tau$.

\begin{figure*}
    \centering
    \includegraphics[width=\linewidth]{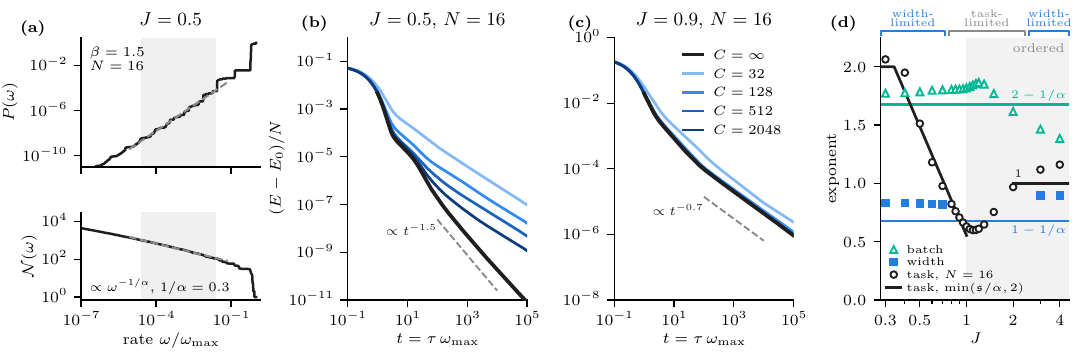}
    \caption{Lazy learning of the Ising chain ($N=16$, pinned end). 
    (a) Weight $P(\omega)$ of the target, in the VMC metric, on modes slower than the rate $\omega$ of the metric-weighted NTK $M^{1/2}KM^{1/2}$ (top) and number of modes faster than $\omega$ (bottom), both power laws (shaded: fit range). The largest of these rates, $\omega_\text{max}$, sets the timescale. (b,c) Energy error for the infinite-width kernel and for exactly frozen finite-width kernels, which follow the $C=\infty$ curve at first, then become width-limited for the easy task (b) but stay task-limited for the harder one (c). (d) Late-time exponents: task $\beta$ (black; line: paramagnet prediction from Eq.~\eqref{eq:task_decay}, $\min(\mathfrak s/\alpha,2)$, and $1$ deep in the ordered phase), width and batch (blue and green; lines: $1-1/\alpha$ and $2-1/\alpha$ predictions; filled squares: observed width-limited exponents). The smallest exponent dominates at late times. Learning curves and fits for (d) are in Fig.~\ref{fig:ising_ntk_fullfuts}, and the finite-width exponents are fit to $E_{C=32}-E_{C=\infty}$ -- in the cases where the dynamics are task-limited, the width exponent is difficult to define.}
    \label{fig:ising_chain_ntk}
\end{figure*}

The above expectation can be made more precise by noting that in Eq.~\eqref{eq:1d_ising_perturbation_series}, the number of terms below a given order $J^u$ is exponentially large in $u$. Ordering the coefficients in Eq.~\eqref{eq:1d_ising_perturbation_series} by magnitude, with $c_k$ the $k$-th largest, we can expect $c_k \sim J^{\mathfrak c\log k}\sim k^{-\mathfrak c\log 1/J}$. In fact, we show in Appendix~\ref{app:ising_series} that, as $J\rightarrow0$,
\begin{equation} \label{eq:task_decay}
    c_k \sim k^{-\frac{\log (J_0/J)}{\log \Phi}}=:k^{-(\mathfrak s+1)/2},~~J_0=1.92,~\Phi=\frac{1+\sqrt 5}{2}
\end{equation}
where this expression defines the exponent $\mathfrak s$ such that the remaining weight in the modes beyond a certain $k$ is 
\begin{equation}\label{eq:s_definition}
    \sum_{k'>k}c_{k'}^2\sim k^{-\mathfrak s}.
\end{equation}
Arranging the rates, Eq.~\eqref{eq:cnn_rates}, in the same order leads to 
\begin{equation}\label{eq:omega_vs_k}
    \omega_k\sim k^{-\alpha}
\end{equation}
with some $\alpha$, so that we may define
\begin{equation} \label{eq:rate_decay}
    \mathcal N(\omega):=\# \{\text{modes } k  \ | \ \omega_k>\omega  \} \sim \omega^{-1/\alpha},
\end{equation}
which is observed to hold well for real CNN kernels in Fig.~\ref{fig:ising_chain_ntk}(a), where we plot $\mathcal N(\omega)$ for a metric-weighted kernel (defined in Sec.~\ref{sub:quadratic_loss}), which for this problem has a shape analogous to the unscaled one. {Once we are close to the ground state, we may assume the energy above the ground state to be quadratic in the difference between our wavefunction and the ground state amplitude; a simplification which we justify momentarily. Under this approximation and} the expectation that by time $\tau$, we learn the $\mathcal N(1/\tau)\sim \tau^{1/\alpha}$ largest modes, we can then expect roughly
\begin{equation} \label{eq:naive_dynamics}
    E(\tau) - E_0 \sim \sum_{k>\tau^{1/\alpha}} c_k^2\sim \tau^{-\mathfrak s/\alpha}=:\tau^{-\beta},
\end{equation}
defining the task exponent $\beta = \mathfrak s/\alpha$. The same exponent may be derived from the power spectrum, $P(\omega)=\sum_{\omega_k<\omega}c_k^2\sim \omega ^\beta$, which counts the total weight on the modes slower than $\omega$. In Fig.~\ref{fig:ising_chain_ntk}(a) and the $C=\infty$ line of Fig.~\ref{fig:ising_chain_ntk}(b), we observe the equivalence of the two definitions of $\beta$. 
The key in deriving this scaling law is the similarity in shape between the form of the connected-cluster expansion Eq.~\eqref{eq:1d_ising_perturbation_series} and the form of the NTK rate function Eq.~\eqref{eq:cnn_rates}. We stress that this similarity only exists for the connected-cluster expansion in this setting, and that if the expansion were not connected, this conclusion would not follow. This serves as another justification for the form in Eq.~\eqref{eq:nn_to_state}, where we chose the linearised neural network to represent the logarithm of the wavefunction rather than the wavefunction directly.

\subsection{Map to supervised learning} \label{sub:quadratic_loss}

At this point it is convenient (and necessary for progress) to make contact with the literature in machine learning theory, which often studies supervised tasks, {commonly with a loss quadratic in the difference between the neural network output and the target. In Eq.~\eqref{eq:naive_dynamics}, we have assumed the energy above the ground state to be quadratic in the offset, and we now turn to a justification.}
While VMC has no fixed targets, it can, at late training times, behave as a supervised learning problem for the ground state $\ket{\psi_0}$ under a particular metric, as we now discuss. 
If we write the network output in terms of a ``residual'' $r:\{\pm 1\}^N \to \mathbb R$ relative to the true ground state $\psi_0$ as 
\begin{equation} \label{eq:residual_der}
    f_\theta(s)=\log \braket{s|\psi_0}+r(s),
\end{equation}
we may expand the energy above the ground state in terms of this residual as
\begin{align} 
    E_\theta-E_0 &= \sum_{ss'}r(s) M_{ss'} r(s') + \mathcal O(r^3)=: \mathcal L_\theta^{(2)} + \mathcal O(r^3) \label{eq:supervised_loss_approx}
\end{align}
where the positive semi-definite metric $M$ is given, in our setting, as $M=D(H-E_0)D$, with $D=\mathrm{diag}(\psi_0)$ for the \textit{normalised} ground state $\psi_0$. In what follows, we truncate the loss Eq.~\eqref{eq:supervised_loss_approx} to quadratic order, $\mathcal L^{(2)}_\theta$, as the relative error in doing so is
\begin{equation} \label{eq:supervised_loss_error}
  \frac{[E_\theta-E_0]-\mathcal L^{(2)}_\theta}{\mathcal L^{(2)}_\theta}\sim\sqrt{\frac{E_\theta-E_0}{N}},
\end{equation}
which vanishes as we approach the ground state. The above is an estimate based on the fact that $r$ is of order $\sqrt{(E_\theta-E_0)/N}$. It is convenient to define the scaled residual $v=M^{1/2}r$ such that $\mathcal L^{(2)}=||v||^2$.
This reformulation allows us to study the dynamics proposed in Eq.~\eqref{eq:naive_dynamics} more precisely. (Note that the same truncation of the loss to quadratic order applies to the all-to-all model, Appendix~\ref{app:allall}, but does not change the conclusions in Sec.~\ref{sub:allallising}.) Another interpretation of this truncation is that we are linearising the wavefunction around the ground state:  $\braket{s|\psi_\theta}=e^{f_\theta(s)}$ is replaced by $\braket{s|\psi_\theta}=\braket{s|\psi_0}(1+r(s))$ for residual $r(s)$ (Eq.~\eqref{eq:residual_der}). This linearisation around the ground state allows for tractable learning dynamics, but does not suffer from the same issues as a linearisation around the initial state $f_\theta(s)=0$, where the NTK can struggle to learn even simple product states \cite{döschl2026interpretabilityneuralquantumstates}.

Since our networks can always be initialised such that $f_\theta(s; \tau = 0)=0~\forall\, s$ (without substantially changing the NTK-driven dynamics), the initial residual is $r(s; \tau = 0)=-\log \braket{s|\psi_0}$. The dynamics of the residual induced by gradient descent on $\mathcal L^{(2)}_\theta$ is linear,
\begin{equation} \label{eq:linearised_dynamics}
    \frac{dr}{d\tau}=-KMr \quad \implies \quad  \frac{d v}{d\tau}=-M^{1/2}KM^{1/2}v.
\end{equation}
To address our VMC problem, let us first consider a simpler problem where $M=\mathbb I_{2^N}$, which would be natural in supervised learning settings. Then, the dynamics in Eq.~\eqref{eq:linearised_dynamics} is diagonal in the Walsh-Hadamard basis (Eq.~\eqref{eq:walsh_hadamad}). 
For $v_k$ the initial weight in mode $k$, it is clear that (assuming $v_k\sim c_k$ and that Eqs.~\eqref{eq:task_decay},~\eqref{eq:rate_decay} hold)
\begin{equation} \label{eq:naive_loss_scaling}
    \mathcal L^{(2)}(\tau)=\sum_k v_k^2 e^{-2\omega_k\tau}\sim \int d\omega \omega^{-1-\frac1\alpha} \omega^{\frac{\mathfrak s+1}{\alpha}}e^{-2\omega\tau}\sim \tau^{-\beta},
\end{equation}
 where $\omega^{-1-1/\alpha}\propto\left|{d\mathcal N}/{d\omega}\right|$ is the spectral density of modes from Eq.~\eqref{eq:rate_decay}, and  $\omega^{\frac{\mathfrak s+1}{\alpha}}$ is the weight in the relevant modes (combining Eqs.~\eqref{eq:s_definition} and \eqref{eq:omega_vs_k}).

{In general, to assess the expected difficulty of a task with respect to a kernel, one should, from Eq.~\eqref{eq:linearised_dynamics}, compare the rates $\omega$ of the composite non-negative Hermitian operator $M^{1/2}KM^{1/2}$ to the initial weights on the re-scaled residuals $v=M^{1/2}r$, rather than directly comparing the rates of the kernel $K$ to the residuals $r$. In the case of the Ising paramagnet, where $D=\text{diag}(\psi_0)$ is sufficiently uniform, the two lead to similar exponents and the same scaling conclusions (up to the cap derived in the next subsection), and we always display the metric-weighted quantities in numerical plots, including Fig.~\ref{fig:ising_chain_ntk}. But in the ordered phase, where $\psi_0$ is concentrated on few configurations with spins mostly aligned, one can only explain the power-law convergence to the ground state once the VMC metric is treated correctly, as in Eq.~\eqref{eq:linearised_dynamics}, as we discuss in Appendix~\ref{app:fm_powerlaw}.
}

\subsection{Role of the VMC metric}

In reality, the VMC metric $M$ is not the identity, and indeed not diagonal in the Walsh-Hadamard basis. Even weak off-diagonal couplings can have profound consequences, as $v_k$ and $\omega_k$ span many orders of magnitude. 
Consider two well-separated pairs of spins, $i,i+1$ and $j,j+1$. Each pair has a large weight and rate $c_{i,i+1}\sim J/4$, $\omega_{i,i+1}\sim \gamma/N$, but the connected weight and rate $c_{i,i+1,j,j+1}$ and $\omega_{i,i+1,j,j+1}$ are suppressed exponentially in $|i-j|$.
Abbreviating the index of the slow eigenvector as $S=(i,i+1,j,j+1)$ and the fast ones as $F_i=(i,i+1)$ and $F_j=(j,j+1)$, we observe that the VMC metric $M$ however involves $\psi_0$ directly rather than its logarithm, and is thus not a connected object. In fact $\braket{\phi_{F_{i,j}}|M|\phi_S}\sim J$, independently of the separation $|i-j|$. The evolution of this slow mode is (in the Walsh basis)
\begin{equation}
    \frac{dr_S}{d\tau}=-\omega_S\left(M_{SS}r_S + M_{SF_i}r_{F_i} + M_{SF_j}r_{F_j}\right).
\end{equation}
The fast mode residuals $r_{F}$ themselves decay over a time $\sim 1/\omega_F $ and act to provide an initial kick $\frac{\omega_S}{\omega_F}M_{SF}c_F$ to the slow mode. This contribution can dominate over the initial value $c_S$. Imagining that slow modes (enumerated by the separation $|i-j|$) of frequencies $\omega_k\sim \exp(-\gamma |i-j|)$ are given an initial weight $v_k\propto \omega_k$ resulting from mixing with local off-diagonal elements, we get
\begin{equation} \label{eq:vmc_loss}
    \mathcal L_\text{VMC}^{(2)}(\tau)=\sum_k v_k^2 e^{-2\omega_k\tau}\sim \int d\omega \, \omega^{-1} \omega^2 e^{-2\omega\tau}\sim \tau^{-2},
\end{equation}
as the density of modes with this specific form is $\propto 1/\omega$. The fact that $M$ is not diagonal in the Walsh basis can thus represent a bottleneck in the training dynamics, giving us an observed exponent 
\begin{equation}\label{eq:vmc_loss_cap}
    E(\tau) - E_0 \sim \tau^{- \min(\beta,2)}
\end{equation}
 when training under VMC. {While this bottleneck originates from the VMC metric, the form of the resulting power law depends on the form of the kernel too; the  result above is specific to an exponentially decaying convolutional filter. In the case of the NTK rate decaying as a power-law of the separation, $\omega_k\sim|i-j|^{-p}$ (which would result from a power-law convolutional filter $T_{rr'}$), the density of modes is $\sim \omega^{-1-1/p}$ and we obtain the scaling prediction $\tau^{-\min(\beta,2-1/p)}$ in place of Eq.~\eqref{eq:vmc_loss_cap}. This particular limitation is due to pairs of separated clusters, but one can envision bottlenecks arising from triplets, or quadruplets of well-separated clusters. While no such process slows the dynamics beyond Eq.~\eqref{eq:vmc_loss_cap} in numerical calculations for the models considered in the present work, it remains possible that for some Hamiltonians, bottlenecks due to the VMC metric could prove to be a significant limitation on the training dynamics.  We stress that this cap of the exponent is specific to variational optimisation of the energy in a problem with a locality structure, and should not be confused with superficially similar saturations for \textit{width} scaling known in the theory of neural scaling laws~\cite{bordelon2025featurelearningimproveneural}.
}
 
\section{Numerical Studies of lazy gradient descent training} \label{sect:finite_width}

Thus far, our analytical treatment has centred on infinite-width networks trained via  gradient descent; even in this idealised setting the exponent is set by the task, that is by the ground state and hence by the phase, and the VMC metric adds a bottleneck that can cap it. However, before we test this prediction against numerical simulations, we must first address additional bottlenecks that emerge from the gap between the infinite-width, perfect-gradient idealisation and actual numerical practice.

\subsection{Bottlenecks from finite width and batch size} \label{sub:width_batch_limit}

As we have flagged, the VMC metric is not the only possible bottleneck in the training dynamics. In fact, more significant limitations are given by the fact that the width $C$ of the network is in practice finite, and that gradient flow of the form Eq.~\eqref{eq:linearised_dynamics} is an idealisation, which is in practice approximated by stochastic gradient descent. Both effects make the optimisation problem off-diagonal in the Walsh-Hadamard basis, and similarly to the VMC metric, can slow down training. These effects have been studied in detail in Refs.~\cite{bordelon2022learningcurvessgdstructured,bordelon2024dynamicalmodelneuralscaling,bordelon2025featurelearningimproveneural,paquette202543phasescomputeoptimalneural}, and we summarise some of the observations here. The definition of the exponents $\alpha,\beta$ in our work agrees with those in Ref.~\cite{bordelon2025featurelearningimproveneural}.

The most important effect of  finite width $C$ is that Eq.~\eqref{eq:kernel_commutes}, which relies on a population average over neurons, holds only approximately for $C < \infty$, such that the finite-$C$ kernel is no longer diagonal in the Walsh basis, and for Walsh modes $A\neq B$ their matrix element $\delta K_{AB}=\braket{\phi_A| K|\phi_B}$ becomes a random variable over different initialisations, where $\text{Var}[\delta K_{AB}] \sim \omega_A\omega_B/C$ is a natural ansatz \cite{bordelon2025featurelearningimproveneural}, following from an assumption of i.i.d. Gaussian features $J_a(s)$ in Eq.~\eqref{eq:jacobian_features}. This induces an additional weight $v_k^2\sim \omega_k/C$ to each slow mode (and not just separated-cluster modes like the VMC loss). In cases where this is the dominant contribution,
\begin{equation} \label{eq:width_loss}
    \mathcal L^{(2)}_\text{width}(\tau) = \frac1C \int d\omega \omega^{-1-\frac{1}{\alpha}} \omega e^{-2\omega\tau}\sim \frac1C \tau^{-(1-\frac1\alpha)}.
\end{equation}

Analogously, noise from a finite batch size $B$ in stochastic gradient descent mixes the modes by introducing $v_k^2\sim \omega_k^2/B$ to the slow modes, giving $\mathcal L^{(2)}_\text{batch}(\tau)\sim \frac1B\tau^{-(2-\frac1\alpha)}$. Combining the contributions from the difficulty of the task (Eq.~\eqref{eq:task_decay}), the VMC optimisation (Eq.~\eqref{eq:vmc_loss}), finite width (Eq.~\eqref{eq:width_loss}) and finite batch, we postulate a form similar to Ref.~\cite{bordelon2025featurelearningimproveneural}, that under lazy training dynamics,
\begin{equation} \label{eq:general_scaling}
    E(\tau)-E_0 \sim \tau^{-\text{min}(\beta,2)}~+~\frac1C \tau^{-(1-1/\alpha)} ~+~\frac1B\tau^{-(2-1/\alpha)}.
\end{equation}
At infinite width $C$ and batch size $B$, very easy tasks ($\beta>2$) are blocked by the VMC contribution, but tasks with $\beta<2$ are solved according to the simple expectation in Eq.~\eqref{eq:naive_dynamics}. In practice, the key competition will be between the task and width terms. For hard tasks, $\beta<1-1/\alpha$, Eq.~\eqref{eq:naive_dynamics} still applies, but when the task and kernel align well, $\beta>1-1/\alpha$, the learning can be controlled by the finite-width term.  

We note that Ref.~\cite{bordelon2025featurelearningimproveneural} finds an additional term $\sim C^{-\alpha\min(2,\beta)}$ which models a representativity bottleneck, something we have not studied here in the NQS setting due to our severe overparametrisation, although given the power-law mapping between our analysis and the work in Ref.~\cite{bordelon2025featurelearningimproveneural}, it is natural to expect a similar term in our scenario; the form may also be inferred from considerations similar to those of Ref.~\cite{CortesRBMBasis2026}.

\subsection{Numerics for Ising chain} \label{sub:ising_ntk_numerics}

We support these claims with numerics in Fig.~\ref{fig:ising_chain_ntk}(b), where the $J=0.5$ Ising chain has $\beta \approx 1.5 > 1-1/\alpha$, and we observe width-limited dynamics at late times, characterised by curves of different width $C$ limiting to significantly different shapes, and no finite-$C$ curve resembling the $C=\infty$ curve at late times. Moving closer to the critical point, the $J=0.9$ problem in Fig.~\ref{fig:ising_chain_ntk}(c) is task-limited with measured slope $\beta \approx 0.7 \approx1-1/\alpha$. There, finite-width curves do closely resemble the infinite-width prediction. {Two effects make the task-domination stronger than suggested by the fact that  $\beta\approx 1-1/\alpha$: first, the empirically observed width exponent, $\approx 0.8$, is slightly more favourable than predicted, and second, from Eq.~\eqref{eq:general_scaling}, even if $\beta>1-1/\alpha$, the width term only starts to dominate for $\tau\gtrsim C^{\frac{1}{\beta-(1-1/\alpha)}}$ which is very large even for moderate $C$ as $\beta\rightarrow1-1/\alpha$. }

Finally, in Fig.~\ref{fig:ising_chain_ntk}(d) we show the task, width and batch exponents and how they depend on the TFIM parameter $J$ in the paramagnetic phase and beyond. Consider first the task exponent, which is predicted to be pinned at $2$ for very small $J$, before depending linearly on $\log J$ in the paramagnetic phase from Eq.~\eqref{eq:task_decay}, as sketched by the solid black line. The observed exponents, obtained by fitting the late-time power law, are seen to follow this trend well.

The width and batch exponents are, however, relatively parameter-independent. {The roughly task-independent nature of these exponents agrees with the $\beta$-independent predictions of $1-1/\alpha$ and $2-1/\alpha$ of Ref.~\cite{bordelon2025featurelearningimproveneural}, but the width exponents in particular are slightly larger (by $\approx0.1$) than the predicted $1-1/\alpha$, which could for example follow from the assumption of i.i.d. Gaussian features $J_a(s)$ in Eq.~\eqref{eq:width_loss} being broken, although we presently do not have a picture of why this improves the width exponent.} For the numerical calculations in Fig.~\ref{fig:ising_chain_ntk}, we do not train complete networks -- rather we initialise them, compute the tangent kernel, and then simulate the exact gradient flow dynamics (no sampling) with that kernel for all times. 

Given the perturbative nature of the argument, it is perhaps surprising that the exponent does not vanish as $J\rightarrow1$, numerically or by the prediction in Eq.~\eqref{eq:task_decay}. The result in Eq.~\eqref{eq:task_decay} holds only asymptotically for $J\ll1$, and the numerical observation can in this case be attributed to the finite size of the system---a finite-size scaling analysis is given in Appendix~\ref{app:finite-size-scaling}. But more broadly, the existence of this type of perturbative expansion is a sufficient, but not necessary, condition for having a power law of the form in Eq.~\eqref{eq:naive_dynamics}. In fact, even in the ferromagnetic phase, we can expect a power-law-like convergence to the ground state. Rather than via perturbation theory in $J$, the expansion there is controlled by the fact that the ground state at large $J$ is a dilute gas of short flipped domains around a polarised state, with density of flipped spins $\sim J^{-2}$. In Appendix~\ref{app:fm_powerlaw}, we argue that as long as we are learning one of the symmetry-broken states (and not the cat state), we can expect roughly a power-law convergence $E(\tau)-E_0\sim \tau^{-1}$ towards the ground state {and the $J\geq2$ points in Fig.~\ref{fig:ising_chain_ntk}(d) seem roughly consistent with this $J\rightarrow\infty$ expectation.}

{ When interpreting the data in Fig.~\ref{fig:ising_chain_ntk} as a model of realistic training dynamics, one should be aware of two approximations being made. One is the idea of approximating the learning dynamics of neural networks by the infinite-width NTK, and the other is building a picture of the infinite-width dynamics themselves by comparison to perturbative expansions, as in Eq.~\eqref{eq:task_decay}, which allow us to build theoretical predictions for the exponents. The differences between the predicted and observed task exponents (differences are of order $\approx 0.1$) can be attributed to the second step, as both Eq.~\eqref{eq:cnn_rates} and Eq.~\eqref{eq:1d_ising_perturbation_series} are only rough approximations of the NTK eigenspectrum and the true perturbative expansion, respectively. This error is absent if one compares the metric-weighted ground state $\sum_{s'}M^{1/2}_{ss'}\log\braket{s'|\psi_0}$ with the true eigenspectrum of the metric-weighted NTK, $M^{1/2}KM^{1/2}$, i.e. computes the power spectrum $P(\omega)$ directly, as in Fig.~\ref{fig:ising_chain_ntk}(a), without any reference to perturbation theory. While this may only be done for relatively small systems in practice, a benefit of this approach is that it is agnostic to our ability to develop a perturbative series analogous to Eq.~\eqref{eq:1d_ising_perturbation_series}, meaning that it may be carried out for any ground state, even where the correct small perturbative parameter is  either non-obvious or even non-existent.}

\subsection{From dynamics to compute-optimal scaling} \label{sub:compute_scaling}

While Eq.~\eqref{eq:general_scaling} has been so far treated as a prediction of the functional form of the training dynamics, expressions of that form can in fact be interpreted as a more general scaling law. For example, the total compute (number of operations done during optimisation) one uses might scale as $F\sim BC\tau$ at large width $C$ -- this assumes that for large $C$, the connectivity between neurons is not all-to-all, i.e. the $W_{l,rr'}$ in Eq.~\eqref{eq:cnn_layer} are all initialised with blocks of size $k=32$ (giving $kC$ rather than $C^2$ parameters per matrix). This changes the infinite-width NTK only by $\sim 1/k$, and we numerically observe no change in practical performance despite the fewer parameters. This grouping is done for all runs in Fig.~\ref{fig:title_fig}(b) and all other $C\geq 512$ runs in the present work. 
Expressions of the form Eq.~\eqref{eq:general_scaling} are  then of practical use, since they may be used to find how to optimally allocate resources, for example how to scale the training time $\tau$ and network size $C$ to optimise the final energy given a fixed compute budget. {Consider a sufficiently large batch size $B$ such that the two largest terms are the task $\tau^{-\beta}$ (assuming $\beta<2$ here) and the width $\frac 1C\tau^{-(1-1/\alpha)}$ bottlenecks. When the task is easy enough that $\beta>1-1/\alpha$ for example, the problem is width-dominated at late times. Given a fixed compute budget $F=C\tau$, we find that the optimal allocation has $C_\text{opt}\sim F^{\frac{\beta-(1-1/\alpha)}{\beta+1/\alpha}}=F^{\rho}$ with $\rho>0$. This behaviour may indeed be seen in Fig.~\ref{fig:title_fig}(b) -- at low compute, narrow networks are seen to perform best, while for large compute, it is better to use larger networks. For the $J=0.5$ run, Eq.~\eqref{eq:general_scaling} together with the width and task exponents from Fig.~\ref{fig:ising_chain_ntk} predicts compute-optimal width scaling $C_\text{opt}\sim F^\rho$ with $\rho\sim 0.4$, which agrees with the empirical observation in Fig.~\ref{fig:title_fig}(b). Understanding power laws in learning dynamics has thus given us a picture of general neural scaling laws.}

\section{Beyond lazy gradient descent} \label{sect:real_networks}
We have thus far treated networks in the idealised approximation of lazy learning: large networks which are initialised in such a way that they are able to fit many functions by varying their parameters only by a small amount. This permitted our theoretical analysis, but comes at the cost of the features, namely the network Jacobian, and thus the NTK, being frozen at initialisation in the $C\to \infty$ limit.
In practice, networks have finite width $C$, or can be initialised in a suitably distinct normalisation \cite{bordelon_self-consistent_2022}, such that the NTK has a non-zero rate of change, and after time $\tau\sim C$, we can expect $K_{\theta(\tau)}- K_{\theta(\tau=0)}\sim \mathcal O(1)$.
A change in the NTK implies a change in the tangent features. Optimisation dynamics with an evolving kernel is referred to as feature learning, or rich dynamics.  The dynamics of feature-learning networks are not as well understood as those of lazy ones. 

Furthermore, our analysis has so far focused on (stochastic) gradient descent (SGD), while NQS in practice tend to be optimised by a different algorithm, stochastic reconfiguration (SR). 

Both SR and feature learning are difficult to treat analytically to the same degree as we have done for lazy SGD above, but in this section we are nonetheless able to use a combination of numerical results, and analytical insights from the lazy SGD theory, to build a picture of how more realistic NQS may learn. 
We begin by introducing and studying SR, and then turn to feature learning. 

\begin{figure*}
    \centering
    \includegraphics[width=\linewidth]{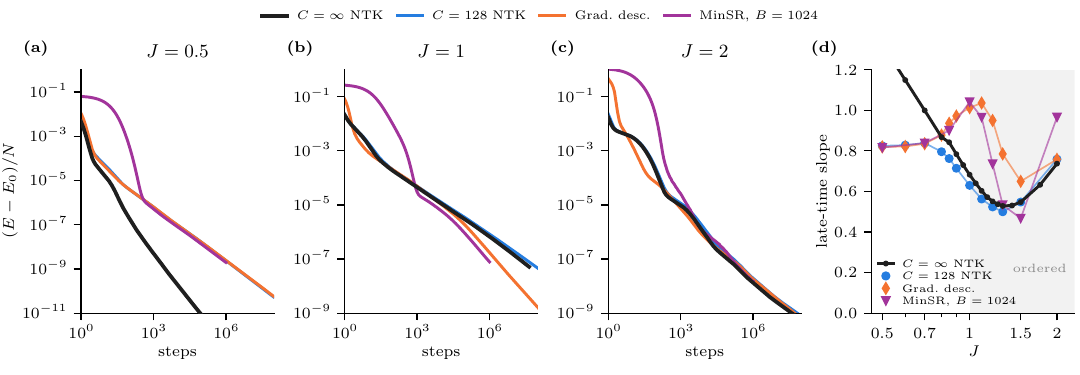}
    \caption{Frozen NTK learning dynamics (black: infinite width, blue: finite width) against a true trained network (orange) and a true network trained with MinSR (purple) throughout the Ising phase diagram. (a,c) In the gapped phases, a full trained network does not outperform a frozen finite-width NTK. (b) At criticality however, the trained network does learn useful features and displays a better slope at late times. In (d) we track the late-time power-law exponent for the various networks and optimisers. MinSR can improve pre-factors, but does not lead to a better late-time slope than an SGD-trained network. The complete data used in (d) is shown in Fig.~\ref{fig:ising_networks_full}.}
    \label{fig:ising_kernel_and_network}
\end{figure*}

\subsection{Stochastic Reconfiguration} \label{sub:minsr}
A popular optimisation algorithm in NQS is Stochastic Reconfiguration (SR, in particular so-called MinSR), which can be thought of as a form of gradient descent in a modified metric \cite{Chen_2024,Rende_2024}. Consider first stochastic gradient descent (SGD) with learning rate $\eta$ and batch size $B$. 
Letting $s_1,\dots,s_B$ denote the sampled configurations, we update the parameters as
\begin{equation}
\theta_a\rightarrow\theta_a-\frac\eta B \sum_{m=1}^B J_{\theta;a}(s_m)~\delta E_\theta(s_m),
\end{equation}
and therefore the update in the wavefunction is, from Eq.~\eqref{eq:sgd_kernel_step},
\begin{equation} \label{eq:ntk_batch_update}
    f_\theta(s)\rightarrow f_\theta(s) - \frac \eta B \sum_{m=1}^B K_\theta(s,s_m)~\delta E_\theta(s_m).
\end{equation}
We observe that, even on the sampled subspace, the update of $f_\theta(s_m)$ depends not only on the physics problem (via $\delta E_\theta(s_m)$), but also on the network's geometry, in particular the NTK acting on said subspace 
\begin{equation}
    \mathcal K_{\theta;nm}:=K_\theta(s_n,s_m).
\end{equation}
The idea of MinSR is to try to remove this dependence on the network's tangent kernel by replacing the local energies $\delta E(s_m)$ with 
$ (\mathcal K_\theta/B + \lambda \mathbb I)^{-1}_{nm}\delta E(s_m)$, where $\lambda>0$ is a small regulator for the case of a singular $\mathcal K_\theta$. This change means that Eq.~\eqref{eq:ntk_batch_update} gets replaced by
\begin{equation} \label{eq:minsr_batch_update}
    f_\theta(s)\rightarrow f_\theta(s) - \frac \eta B \sum_{m,n=1}^B K_\theta(s,s_n)~(\mathcal K_\theta/B+\lambda \mathbb I)^{-1}_{nm}~\delta E_\theta(s_m).
\end{equation}
Evaluated on the sampled subspace, this becomes
\begin{equation}
    f_\theta(s_m)\rightarrow f_\theta(s_m)-\eta~\delta E_\theta(s_m) +\mathcal O(\lambda),
\end{equation}
which at small $\lambda$ resembles imaginary-time evolution, $e^{-\eta H}$. This feature makes it attractive as an optimisation algorithm, as imaginary-time evolution can converge to ground states very quickly.

Our wide limit, where the NTK is frozen, $K_\theta\rightarrow K$, is a natural starting point to understand how this algorithm works. Denoting with $F_k=\sum_m h_k(s_m) \delta E_\theta(s_m)$ the force onto NTK eigenmode $k$, we first observe that, for $f_k$ the projection of $f_\theta(s)$ onto mode $h_k$, and for $B\gg 2^N$ uniformly distributed samples,
\begin{equation} \label{eq:inf_sample_SR}
    \frac{df_k}{d\tau} \underset{B\rightarrow\infty}{=} -\frac{\omega_k}{\omega_k+\lambda} F_k.
\end{equation}
Indeed, for modes with a rate $\omega_k\gg\lambda$ in the NTK, this essentially whitens the NTK spectrum, removing the effects of the network's tangent geometry for the fast modes. But for any non-zero $\lambda$, there are modes in the NTK spectrum with $\omega_k\ll\lambda$, for which no such effect is seen. While it may appear that taking $\lambda\rightarrow0$ can resolve this, a similar regularisation effect also happens when SR is done with a finite number of (either Born or uniform) samples $B$. Assuming the modes $\omega_k$ are ordered in $k$, we can expect the inversion of the $B\times B$ subsampled matrix $\mathcal K$ to only resolve the modes $\omega_k$ with $k\ll B$, i.e. only the largest modes, and not the smaller modes with $k\gg B$. Similarly to Eq.~\eqref{eq:inf_sample_SR}, this effectively flattens the NTK spectrum for the large modes, but not for the small modes. 

Consider now a learning scenario similar to the one treated above, where the kernel rates go as $\omega_k\sim k^{-\alpha}$ and the task power spectrum is  $P(\omega)=\sum_{\omega_k<\omega}c_k^2\sim\omega^\beta$. At early times in the training dynamics, most of the loss is concentrated in modes with large $\omega_k$, which can be inverted by Eq.~\eqref{eq:inf_sample_SR}, and consequently the evolution of the state closely resembles imaginary-time evolution, with the energy falling exponentially in time. But once the network has learned the projection of the wavefunction onto the large modes of the NTK, the learning proceeds on modes with $\omega_k$ too small to be inverted by Eq.~\eqref{eq:inf_sample_SR}, leading to learning dynamics $\frac{df_k}{d\tau}\propto -\omega_kF_k$, similar to those of SGD, in particular to a learning dynamics with a power-law convergence to the ground state at late times. We numerically demonstrate this in Appendix~\ref{app:minsr}, where it may be clearly seen that the MinSR learning curve follows imaginary-time evolution initially, before transitioning to behaviour consistent with a power-law
at late times, confirming the ubiquity of late-time power-law structures in the optimisation dynamics of overparametrised NQS.

\subsection{Feature learning} \label{sub:feature_learning}
The finite width of realistic networks has two important effects: one is that it changes the NTK at initialisation, as we analysed in Sec.~\ref{sub:width_batch_limit}, but more importantly, it allows the network to change its NTK. In particular, after training for a time $\tau\sim C$, Eq.~\eqref{eq:ntk_changerate} predicts that the NTK has had the time to evolve meaningfully. This evolution in $K_\theta(s,s')$, which implies an evolution in the tangent features $J_{\theta;a}(s)$, is known as feature learning, and is generally expected to improve the training dynamics. In principle, the network can essentially adapt the eigenvectors of $K_\theta$ such that they better suit the task. 

Feature learning, however, is a highly nonlinear phenomenon, and it is difficult to build a picture of it that is as clear as what we have developed for lazy dynamics in Sec.~\ref{sect:infinite_wide}. Thus in this section, we turn to numerical simulations which help us identify where in the Ising phase diagram feature learning matters most. A hint is offered by the simplified model of feature learning presented in Ref.~\cite{bordelon2025featurelearningimproveneural}, which argues that feature learning matters only for sufficiently difficult tasks, i.e. only in cases where $\beta<1$, where it improves the power-law. A heuristic for this is simply that a rapidly decaying loss does not give the network time to meaningfully change its features. For example, if the loss falls as $\mathcal L(\tau)\sim \tau^{-\beta}$ with $\beta>1$, any parameter $\theta_a$ moves only a finite distance from its value at initialisation (although this does not immediately imply no feature learning). 

In Fig.~\ref{fig:ising_kernel_and_network} we compare the training dynamics of a true 3-layer CNN of width $C=128$ to the expected frozen-kernel dynamics of the same network, and to the frozen-kernel dynamics of the infinitely wide network. In Fig.~\ref{fig:ising_kernel_and_network}(a), we observe that in the width-limited paramagnetic dynamics, feature learning does not improve the performance, and the NTK remains a good approximation to the true training dynamics for all times tested. A hypothesis may be that the initial tangent kernel eigenspectrum already matches the perturbative expansion very well, and that adjusting the kernel does not help a lot. In the ordered phase, Fig.~\ref{fig:ising_kernel_and_network}(c), the NTK curve approximates the true dynamics equally well: in this state, as discussed in Appendix~\ref{app:fm_powerlaw}, the loss at late times is dominated by rare configurations of long flipped domains, and the training rate is limited by the small weight these configurations carry in the VMC metric, which may explain why feature learning does not improve the convergence. 

The situation at criticality, Fig.~\ref{fig:ising_kernel_and_network}(b), is more interesting. There, the true network follows the frozen curve initially, but eventually begins to outperform it with slope $\sim\tau^{-1.0}$ at late times, faster than the frozen kernel's $\sim\tau^{-0.6}$. This is a clear indication of feature learning improving the asymptotic behaviour, i.e. the network learning a non-trivial representation of the ground-state wavefunction, although details of the mechanism of how this is done are not presently understood. In Fig.~\ref{fig:ising_kernel_and_network}(d), we show the evolution of the late-time exponent for the infinite-width NTK, finite-width NTK and true trained network as a function of the coupling strength $J$, showing agreement between the lazy and trained networks deep in the gapped phases, but a clear discrepancy in a finite region around the critical point. The observation that feature learning matters most when the task is hard, i.e. when $\beta$ is small, is consistent with the conclusions of Ref.~\cite{bordelon2025featurelearningimproveneural}.

In Fig.~\ref{fig:ising_kernel_and_network} we also make the comparison between the trained network (trained using gradient descent) and the same network, trained with MinSR (for batch size $B=1024$). As discussed in Sec.~\ref{sub:minsr}, the two methods differ in the initial training dynamics, but at late times both seem to converge to the same power-law behaviour, with similar exponents, {at least in the paramagnetic phase. Away from it, the derived exponents differ, largely due to being fit on different windows, as MinSR dynamics have not been run for long times and the full data in Fig.~\ref{fig:ising_networks_full} shows no indication of a more favourable asymptotic exponent with MinSR.} Being trained on a real network, the MinSR method does, like gradient descent, learn non-trivial features at criticality, but not elsewhere. We note that the optimiser hyper-parameters (batch size, MinSR regulariser, learning rate) were not tuned, so Fig.~\ref{fig:ising_kernel_and_network} should not be taken as an indication that MinSR is no better than gradient descent (in fact, prior work finds it to be better \cite{Chen_2024,Rende_2024}), but simply as the statement that the eventual power-law convergence to the ground state is of the same form for both. The key observation remains that power-law tails in training dynamics (and the neural scaling laws derived from them, Sec.~\ref{sub:compute_scaling}) remain present when training real networks, in some cases with a different, improved exponent. The exponent seems to be fixed by the target state and the network architecture, and independent of details of the optimiser (SGD versus SR).

\section{Discussion} \label{sect:conclusions}
We have discussed aspects of the appearance of scaling laws, in particular of power-law convergence to the ground state, when training large neural networks to variationally optimise wavefunctions for many-body Hamiltonians.
The ideas discussed here supply a starting point for any further exploration of how neural networks learn quantum ground states, insofar as perturbing around the NTK regime can offer a controlled expansion to understand real networks. 
While learning the TFIM ground state with a CNN has proven enough to demonstrate the appearance of scaling laws (with a rich multitude of regimes for the power-law convergence), practical applications consider both more complicated Hamiltonians, and more complicated network architectures. 

Consider first extensions to wider classes of Hamiltonians. 
The points of the Ising phase diagram which we have understood so far were stoquastic (had a basis with a positive real ground state wavefunction) and gapped, but it turns out that neither condition is necessary. 
In Appendix~\ref{app:general_stoquastic}, we extend our analysis to non-stoquastic Hamiltonians with complex wavefunctions, and in Appendix~\ref{app:annni}, we demonstrate that a lazy network can learn the ground state of a gapless critical model with power-law convergence to the ground state. 
The conclusions reached in this paper are thus much more general than stoquastic or gapped Hamiltonians, but it remains to be seen exactly what is the most general setting under which scaling laws emerge cleanly. 
In forthcoming work, we demonstrate scaling laws for some classes of tensor network states. 
Note also that, while the spatially local examples in this paper are all one-dimensional, much of the analysis carries over well to higher spatial dimensions.

A second, related extension is to more architectures. We remark that a wide, lazy limit may be defined for many architectures, including transformers \cite{yang_tensor_2020}. 
Perhaps the most interesting architecture extensions would be to problems with different Hilbert space structure, in particular to fermionic Hamiltonians either on a lattice or in the continuum. In fermionic architectures, the connection between the neural network's output and the wavefunction is different -- in the present work, the neural network predicts the logarithm of the wavefunction amplitude, but this does not enforce the correct exchange statistics, necessitating a different formulation. This raises new questions -- what does learning a certain NTK eigenmode mean for a fermionic wavefunction? Are there solvable fermionic reference Hamiltonians where one can understand the training dynamics in detail?

Learning quantum ground states may serve as a useful platform to study how neural networks work generally, and in particular how they learn non-trivial features of data. 
For example, the ground state amplitudes of the critical Ising chain are a complicated function of the spin configurations, reflecting its power-law correlations, which the lazy network does not learn well at all (asymptotically near-zero exponent for large systems). A trained network however does learn the ground state much quicker, roughly as $\tau^{-1}$; this calls for understanding.  In particular, the fact that the critical ground state  is complicated, yet well understood through mapping to free fermions, might make it a useful platform to study the effects of feature learning; it is more complicated than various models typically studied in machine learning, yet more universal and much better understood than real-world data.

Conversely, the empirical success of NQS raises new questions about many-body physics. The broad issue of when large neural networks can be good general-purpose tools for the variational many-body problem remains theoretically open, but we believe that, as with similar questions for other structured families of data, a satisfactorily detailed answer requires statistical quantities that focus on the relevant universal characteristics of the data, in this case ground-state wavefunctions. In particular, empirically, NQS optimisation hardly gets stuck in local minima of $E_\theta$, even when the parameter count $p$ is much less than the Hilbert space dimension, in particular when it is $\text{poly}(N)$, and indeed simple algorithms such as gradient descent achieve constant additive approximations to $E_0$ in polynomial time. In this sense, the network is effectively overparametrised for learning ground states. (Such efficiency would be absent if we were learning structureless Haar-random states.) Can one build a detailed picture of the appropriate notion of effective overparametrisation and model complexity for NQS? Are there Hamiltonians for which no polynomial-sized network can approximately learn the ground state in polynomial time?

\section*{Data and code availability}
The code used to generate the results of this paper, the processed data behind every figure, and the scripts that
produce the figures are openly available at \url{https://github.com/Oxford-QCMT-Parameswaran/lazy-nqs-scaling-laws}~\cite{lazynqs_code}.

\begin{acknowledgments}
We thank Giulio Biroli, Antoine Georges, Nils Niggemann, Antonello Scardicchio, Steve Simon, Attila Szabó, and Pierfrancesco Urbani for discussions. Claude Fable 5.2 and Claude Opus 5.5 were used for help with coding and plotting the data, and with the analytical calculations in the critical state extension in Appendix~\ref{app:annni}.

We  acknowledge funding from a Leverhulme Trust International Professorship grant (No. LIP-202-014, T.L.) and a UKRI Frontier Research Consolidator Grant (under the Horizon Europe Guarantee, Grant No. EP/Z002419/1, S.A.P.).
    
\end{acknowledgments}

\bibliography{references}

\appendix

\section{Order-by-order energies of the all-to-all Ising model} \label{app:allall}
In this appendix, we justify the form of the series in Eq.~\eqref{eq:allall_logpsi_series} and the energies in Eq.~\eqref{eq:allall_plateaus}. Within the permutation-symmetric sector, the Hamiltonian Eq.~\eqref{eq:all_all_ising} is that of a single spin of length $N/2$, which approaches the classical limit for $N$ large~\cite{Dusuel_2004,Dusuel_2005,PhysRevLett.49.478}. The logarithm of the ground state is extensive in the magnetisation per spin $m=\mu/\sqrt N$, order by order in $1/N$,
\begin{equation} \label{eq:allall_semiclassical}
    \log\psi_0=\sum_{\ell\geq0}N^{1-\ell}S_\ell(m),\qquad S_\ell(m)=\sum_{k\geq1}a_{k\ell}\,m^{2k},
\end{equation}
with $S_\ell$ even by the $\mathbb Z_2$ symmetry. Inserting $m=\mu/\sqrt N$ gives Eq.~\eqref{eq:allall_logpsi_series}. At leading order this is the Holstein-Primakoff expansion, $\sum_iX_i=N-2a^\dagger a$ and $\sum_iZ_i\simeq\sqrt N(a+a^\dagger)$, which turns Eq.~\eqref{eq:all_all_ising} into a harmonic oscillator of frequency $2\sqrt{1-J}$ in the coordinate $\mu$. Relative to the uniform state its ground state is the Gaussian $\psi_0=\exp(a_{10}\mu^2)$ with $a_{10}=(1-\sqrt{1-J})/4$, and the higher $a_{k0}$ come from the anharmonic terms of the $1/N$ expansion.

The size of these coefficients is fixed by two arguments. For $J\ll1$, they follow from the connected-cluster expansion: every pair of spins is coupled with strength $J/N$, and a connected cluster on $2k$ spins needs at least $2k-1$ bonds, so the coefficient of $s_{i_1}\cdots s_{i_{2k}}$ is $\sim(J/N)^{2k-1}$. Summing over the spins, $(\sum_is_i)^{2k}=N^k\mu^{2k}$, gives $a_{k0}\sim J^{2k-1}$. For $1-J\ll1$, the classical energy per spin, $-\sqrt{1-m^2}-Jm^2/2\simeq-1+(1-J)m^2/2+m^4/8$, has a single scale $m_*\sim(1-J)^{1/2}$, at which its value is $\sim(1-J)^2$ and the oscillator frequency is $\sim(1-J)^{1/2}$. The singular part of $S_0$ is therefore $(1-J)^{3/2}$ times a function of $m/m_*$, i.e.\ $a_{k0}\sim(1-J)^{3/2-k}$ for $k\geq2$. With the typical $\mu^2\sim(1-J)^{-1/2}$ of the Gaussian, the term of order $\mu^{2k}$ is then of relative size $[N(1-J)^{3/2}]^{1-k}$, the known scaling variable of this model~\cite{Dusuel_2004,Dusuel_2005,PhysRevLett.49.478}.

Now suppose the network has learned the best polynomial of order $2\ell$ in $\mu$. To leading order in $1/N$, the residual is the part of the next term, $a_{\ell+1,0}\,\mu^{2\ell+2}/N^{\ell}$, that is orthogonal to polynomials of lower order, and by Eq.~\eqref{eq:supervised_loss_approx} the energy error is quadratic in it -- the metric $M$ contributes only an $\mathcal O(1)$ factor in this case, and does not change the scaling. This gives $\Delta E^{(2\ell)}\sim J^{4\ell+2}N^{-2\ell}$ for $J\ll1$ and $\Delta E^{(2\ell)}\sim[(1-J)^{3/2}N]^{-2\ell}$ for $1-J\ll1$, where in the latter case we do not keep track of an overall power of $1-J$. 

\section{Perturbative expansion of the Ising paramagnet} \label{app:ising_series}
In this appendix, we describe the structure of the expansion Eq.~\eqref{eq:ising_expansion_form} at small $J$, from which the bound Eq.~\eqref{eq:1d_ising_perturbation_series} and the sorted form Eq.~\eqref{eq:task_decay} follow. At $J=0$ the ground state is uniform and $\log\braket{s|\psi_0}=0$. Acting on it, a bond term $-JZ_iZ_{i+1}$ flips two neighbouring spins in the $X$ basis at an energy cost of $4$, so that to first order $\log\braket{s|\psi_0}=\frac J4\sum_is_is_{i+1}+\frac J2s_1$. The final term comes from the boundary $-JZ_1$ which flips one spin and costs an energy $2$. At higher orders the logarithm receives contributions only from connected clusters of bonds~\cite{datta2003expansionsquasiparticlestatesspin}. A cluster contributes to $c_{i_1\cdots i_\ell}$ only if the product of its bond terms is $Z_{i_1}\cdots Z_{i_\ell}$, i.e.\ if it contains each bond in the intervals $[i_{2k-1},i_{2k}]$ an odd number of times and every other bond an even number of times. The smallest such cluster covers each interval once and, to remain connected, each gap $[i_{2k},i_{2k+1}]$ between them twice. The coefficient therefore first appears in the bulk at order
\begin{equation} \label{eq:ising_order}
    n=|i_\ell-i_1|+\sum_{k=1}^{\ell/2-1}\left(i_{2k+1}-i_{2k}\right),
\end{equation}
the span plus the total length of the gaps, with
\begin{equation} \label{eq:ising_leading_coefficient}
    |c_{i_1\cdots i_\ell}|=A_{i_1\cdots i_\ell}\left(\frac J4\right)^{n}\left[1+\mathcal O(J)\right],
\end{equation}
where the positive integer $A_{i_1\cdots i_\ell}$ counts the leading-order contributions, and a modification of $J/4\rightarrow J/2$ must be made for terms involving boundary contributions. For two bulk spins a distance $d$ apart it is the Catalan number $\mathrm{Cat}_{d-1}$, giving $c_{i,i+d}\simeq J^d/(4\sqrt\pi\,d^{3/2})$ at large $d$. At leading order the largest value of $A/4^n$ is $1/4$, attained by the nearest-neighbour pair, so that $|c_{i_1\cdots i_\ell}|\leq J^n$. Since each of the $\ell/2-1$ gaps has length at least one, $n\geq|i_\ell-i_1|+\ell/2-1$, which gives Eq.~\eqref{eq:1d_ising_perturbation_series}.

To sort the coefficients by magnitude we need the number of them at each order. Walking from $i_1$ to $i_\ell$, by Eq.~\eqref{eq:ising_order} each unit step costs one power of $J$ inside an interval and two inside a gap. A coefficient of order $n$ starting at a given site is thus an ordered sequence of $1$'s and $2$'s which sums to $n$ and begins and ends with a $1$. For $n\geq2$ there are $F_{n-1}\sim\Phi^n$ such sequences, where $F_n$ are the Fibonacci numbers and $\Phi=(1+\sqrt5)/2$. The typical coefficient of order $n$ is of size $(J/J_0)^n$, with
\begin{equation}
    J_0=4e^{-\kappa},\qquad\kappa=\lim_{n\to\infty}\frac{\langle\log A\rangle_n}{n},
\end{equation}
where the average is over all coefficients of order $n$. From the exact leading coefficients of every such term up to $n=17$ we find $\kappa\approx0.733$, i.e.\ $J_0\approx1.92$. (The two-spin terms alone would give $\kappa=\log4$, but the far more numerous terms with several intervals have smaller $A$.) The $k$-th largest coefficient per site then has $k\sim\Phi^n$, i.e.\ $n\simeq\log k/\log\Phi$, and
\begin{equation}
    c_k\sim\left(\frac J{J_0}\right)^{\log k/\log\Phi}=k^{-\log(J_0/J)/\log\Phi},
\end{equation}
which is Eq.~\eqref{eq:task_decay}; summing the squares beyond $k$ gives Eq.~\eqref{eq:s_definition} with $\mathfrak s=2\log(J_0/J)/\log\Phi-1$. This form is asymptotic as $J\to0$. At finite $J$ the larger values of $A$ weigh more and the effective $J_0$ drifts slowly downwards, to $1.86$ at $J=0.3$ and $1.80$ at $J=0.7$, and as $J\to1$ the coefficients cease to decay exponentially with $n$ and the power law is lost (Appendix~\ref{app:finite-size-scaling}).

\section{Ising ferromagnet} \label{app:fm_powerlaw}
In this appendix, we explain the emergence of a power-law in training time when learning a polarised (magnetised) ground state in the ferromagnetic phase of the TFIM. As $J\rightarrow\infty$, the ground state may be taken as the up state, $\ket{\psi_0}=\ket{11\cdots1}$. Expanding in $1/J$, we find that the ground state at finite coupling is this state dressed by a dilute gas of flipped domains, with a fraction $\sim 1/(16J^{2})$ of spins flipped. The probability for seeing a domain of length $\ell$ is $\sim J^{-2\ell}$. 

Focusing on the late-time tail where we are close to the ground state, Eq.~\eqref{eq:supervised_loss_approx} may be exactly re-written for all $J$ as 
\begin{equation}
    \mathcal L^{(2)} = \frac12\sum_{s}\sum_{i=1}^N \psi_0(s)\psi_0(\bar s_{(i)})\left[ r(s)-r(\bar s_{(i)})\right]^2
\end{equation}
where the dependence on $J$ is carried by the form of the ground state, $\psi_0$, and $\bar s_{(i)}=X_is$ is the configuration $s$ of spins with spin $i$ flipped. The crucial object to consider then is $v_f=\sqrt{q_f}[r(s)-r(\bar s_{(i)})]$ where $f=(s,i)$ describes the full spin-flip and $q_f=\psi_0(s)\psi_0(\bar s_{(i)})$, leading to $\mathcal L^{(2)}=\frac12\sum_f v_f^2$. We may re-write the learning dynamics, with $f'=(s',i')$, as
\begin{equation}
\begin{split}
    \mathcal L^{(2)}&=\frac12\sum_f v_f^2, ~~~~~~ \frac{d v_f}{d\tau}=-\frac12\sum_{f'} \sqrt{q_f}S_{ff'} \sqrt{q_{f'}} v_{f'} \\
    S_{ff'}&=K(s,s')-K(\bar s_{(i)},s')-K(s,\bar{s}'_{(i')})+K(\bar s_{(i)},\bar s'_{(i')}),
\end{split}
\end{equation}
from which it is clear that the learning dynamics are controlled by the eigenspectrum of $\sqrt {q_f} S_{ff'}\sqrt{q_{f'}}$, and the initial weights on the $v_f$. This so far is entirely general. In the paramagnetic phase, $q_f$ are relatively uniform, and this spectrum resembles the Walsh spectrum of $K$ itself, but in the ordered phase, $q_f$ varies over many orders of magnitude and we must consider it when diagonalising for the modes. In particular, if $f=(s,i)$ contains a domain of $\ell$ flipped spins in $s$, we can expect $q_f\sim J^{-2\ell}$. 

At large $J$ the eigenspectrum of $\sqrt{q_f}S_{ff'}\sqrt{q_{f'}}$ is dominated by the factors $q_f$, and splits roughly into levels organised by the average number of flipped spins (in the $Z$ basis, relative to the ``all up'' background) in an eigenvector, where eigenvectors with $\ell$ flipped spins are given a rate $\omega_\ell \sim J^{-2\ell}$. The penalty for an incorrect amplitude on a configuration of $\ell$ flipped spins is suppressed as $J^{-2\ell}$ due to such configurations being unlikely in the Born measure $|\psi_0|^2$ -- equivalently, if $r$ is $\mathcal O(1)$, then $v_\ell\sim\mathcal O(J^{-\ell})$. As with the paramagnet, learning the logarithm of the wavefunction means that we only need to learn connected terms, i.e. connected spin-flip clusters, which means that the number of terms to be learned does not increase with the number of flipped spins $\ell$. The loss at time $\tau$ is thus
\begin{equation}
    \mathcal L^{(2)}(\tau)\sim  \sum_\ell (J^{-\ell})^2 e^{-J^{-2\ell}\tau}\sim\int \frac{d\omega}{\omega} \omega e^{-\omega\tau}\sim \tau^{-1},
\end{equation}
a universal power law deep in the ordered phase. We note that the separation of the spectrum of rates into levels labelled by an integer $\ell$ is reminiscent of the all-to-all Ising model in Sec.~\ref{sub:allallising}. Despite the different origin, it remains the case here that for very large $J$, the power-law gives way to a stepped function oscillating around $\tau^{-1}$, with the period being $\sim \log J$ on the log-time scale. The onset of such steps can be seen in the oscillations around a constant slope for large $J$ in Fig.~\ref{fig:ising_ntk_fullfuts}.

\section{MinSR and imaginary time evolution} \label{app:minsr}

In Sec.~\ref{sub:minsr}, we discussed the MinSR algorithm, and how it may relate to imaginary-time evolution. We observed that if the weights in the ground state match nicely with the NTK rates $\omega_k$, then we can expect that when early modes are being learned, the matrix inversion in Eq.~\eqref{eq:minsr_batch_update} allows the learning dynamics to emulate imaginary-time evolution. But when either the rate of the largest unlearned mode $\omega_k$ falls below the regulator $\lambda$, or when $k\gtrsim B$, i.e. when the number of modes larger than $\omega_k$ is comparable to the batch size, the matrix inversion can no longer resolve these modes, and the learning dynamics begin to resemble those of SGD, with power-law convergence to the ground state.
\begin{figure}
    \centering
    \includegraphics[width=\linewidth]{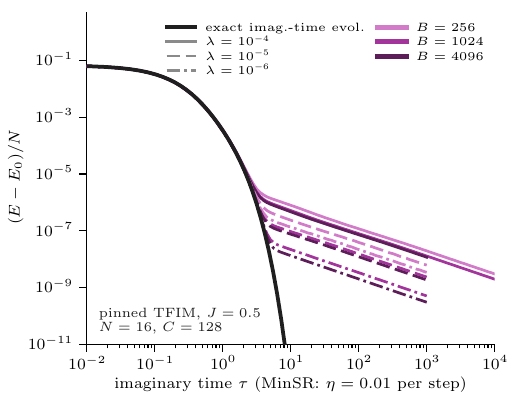}
    \caption{Optimisation dynamics of the MinSR algorithm versus imaginary-time evolution for various batch sizes $B$ and regulators $\lambda$. MinSR is able to mimic imaginary-time evolution initially, but once the rates $\omega$ of the modes carrying the remaining loss become sufficiently small, MinSR crosses over into SGD-like behaviour, with power-law convergence to the eventual ground state. The crossover point depends on $B$ and $\lambda$, but the late-time power-law slope does not. 
    }
    \label{fig:minsr_vs_imag_time}
\end{figure}

In Fig.~\ref{fig:minsr_vs_imag_time}, we plot the evolution of the expected energy as a function of training time, comparing the MinSR learning curves to the expected behaviour of full imaginary-time evolution for a small system. The results confirm the picture in Sec.~\ref{sub:minsr}: at early times, the MinSR curves closely resemble imaginary-time evolution, but at a point which depends on the batch size $B$ and the regulator $\lambda$, the curves depart from the exponential convergence towards the ground state, and begin to show power-law convergence, just as SGD.
We stress that this departure is not an issue of limited expressivity, but it is simply a consequence of the fact that one can only hope that MinSR resembles imaginary-time evolution while modes which can be resolved by the finite batch $B$ are being learned.

The slope of the late-time power-law tail, which we identify as the universal feature, empirically appears to be equal between MinSR and SGD. We thus reach the conclusion that at late times, the form by which the two optimisers converge towards the ground state is the same for both, $E_\text{MinSR}(\tau)-E_0=A_\text{MinSR}\tau^{-\beta}$ and $E_\text{SGD}(\tau)-E_0=A_\text{SGD}\tau^{-\beta}$. But we stress that this does not in any way imply that MinSR is not significantly faster -- for large $B$ and small $\lambda$, one can expect $A_\text{MinSR}\ll A_\text{SGD}$, so after a given training time, MinSR might be much closer to the ground state than SGD, even if MinSR and SGD both approach the ground state as a power-law of the same power.

\section{Scaling with system size and Ising criticality} \label{app:finite-size-scaling}
\begin{figure}
    \centering
    \includegraphics[width=\linewidth]{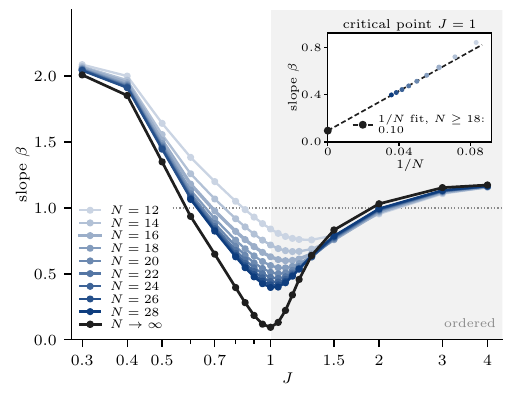}
    \caption{System-size dependence of the infinite-width $C=\infty$ NTK exponent $\beta$ for the TFIM. As system size is increased, the exponents in the gapped phases (both ordered and disordered) remain stable, while the critical exponent decreases, with a $1/N$ extrapolation (black line, also shown in inset for $J=1$) predicting a slope close to zero for long critical chains. For $J<1$, the $N\rightarrow\infty$ extrapolation of the slope $\beta$ is linear in $\log1/J$, as our theory predicts.}
    \label{fig:finite_size_ntk}
\end{figure}

We consider how stable our conclusions are in the limit of many spins, $N\gg1$. To this end, we compute the infinite-width NTK slope $\beta$ for the TFIM throughout its phase diagram in Fig.~\ref{fig:finite_size_ntk}.
Within the gapped phases, the finite-size effects are less significant, but at criticality, $J=1$, we observe a significant decrease in the exponent with system size. Extrapolation linear in $1/N$ suggests a power-law of slope $\beta\sim 0.1$ in the thermodynamic limit, and it remains possible that the true critical exponent is close to zero. We stress however that criticality does not directly imply a zero exponent in the power-law, and in Appendix~\ref{app:annni} we identify a critical point with a power-law convergence to the ground state with the NTK.

\section{The tangent kernel for a CNN} \label{app:cnn_ntk}
\begin{figure*}
    \includegraphics[width=\textwidth]{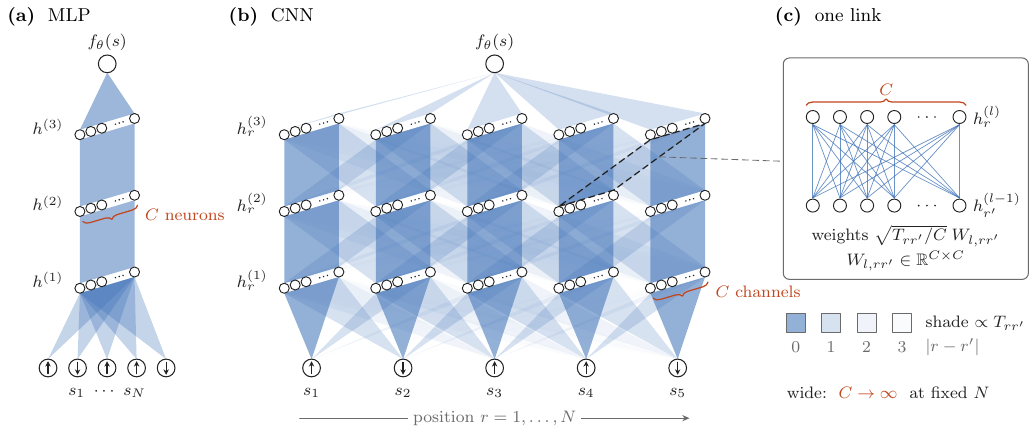}
    \caption{The networks used in this work, drawn for $N=5$ spins and $D=3$ hidden layers. (a) In the MLP, Eq.~\eqref{eq:mlp_def}, each hidden layer is a vector $h^{(l)}$ of $C$ neurons, connected all-to-all to the layer below. (b) In the CNN, Eq.~\eqref{eq:cnn_layer}, every position $r$ of the chain carries its own vector $h^{(l)}_r$ of $C$ neurons (channels), and the links between positions $r'$ and $r$ are weighted by the filter $T_{rr'}$ (shading), which decays with $|r-r'|$. (c) Each link is a $C\times C$ matrix of independent Gaussian weights. The width of the CNN is the number of channels $C$ at each position: the infinite-width limit is $C\to\infty$ with $N$, $D$ and the filter held fixed. }
    \label{fig:cnn_sketch}
\end{figure*}

In this appendix, we extend our analysis of the MLP's Neural Tangent Kernel in Section~\ref{sub:mlp_ntk} to the NTK of the CNN defined in Eq.~\eqref{eq:cnn_layer}, and demonstrate how the rate spectrum Eq.~\eqref{eq:cnn_rates} follows. Fig.~\ref{fig:cnn_sketch} illustrates how a CNN architecture differs from an MLP, and in particular what a large width $C$ means in a CNN.
As in Sec.~\ref{sub:mlp_ntk}, we use a first-layer kernel as a proxy for the true NTK. In particular, the activations in the first layer are, from Eq.~\eqref{eq:cnn_layer}, (again suppressing the biases $b_{1,r}$ for simplicity)
\begin{equation} \label{eq:cnn_app_onelayer}
    h^{(1)}_r(s) = \sigma\left(\sum_{r'}\sqrt{T_{rr'}}{W_{1,rr'} s_{r'}}\right)
\end{equation}
We may now define a kernel at each position and a total first layer kernel,
\begin{equation}
    \mathcal C^{(1)}_r(s,s')=\frac{1}{C} h^{(1)}_r(s)\cdot h_r^{(1)}(s'),~~~~\mathcal{C}^{(1)}=\sum_r \mathcal C_r^{(1)}.
\end{equation}
The full NTK resembles the form of $\mathcal C^{(1)}$ in many aspects, and we first study its eigenspectrum.

\subsection{Eigenvalues and eigenvectors}
Consider any $\mathcal C^{(1)}_r(s,s')$. The key realisation is that we may re-define the spin variables to $S_{r;r'}=\sqrt{NT_{rr'}}s_{r'}$, which allows us to rewrite Eq.~\eqref{eq:cnn_app_onelayer} as 
\begin{equation} \label{eq:cnn_to_mlp_map}
    h^{(1)}_r =\sigma\left(\sum_{r'} W_{1,rr'}S_{r;r'}/\sqrt{N}\right),
\end{equation}
which is exactly the all-to-all MLP form in Eq.~\eqref{eq:mlp_def} with the replacement $s_{r'}\rightarrow S_{r;r'}=\sqrt{NT_{rr'}} s_{r'}$. As such, many of the properties of the MLP NTK can be carried over immediately. The rotational invariance only remains in the re-scaled variables $S_{r;r'}$ and not in the original $s_{r'}$, but the identity $K(s,s')=K(\bar s_{(i)},\bar s'_{(i)})$ holds for both the original and re-scaled variables. This in particular means that
\begin{equation}
    [\mathcal C^{(1)}_r,X_{r'}]=0~\forall r,r'.
\end{equation}
From this, we see that the eigenvectors are indeed still the Walsh-Hadamard basis of Eq.~\eqref{eq:walsh_hadamad}. From the mapping to the MLP layer in Eq.~\eqref{eq:cnn_to_mlp_map} and from the MLP eigenvalues in Eq.~\eqref{eq:innerprod_ntk_eigenspectrum}, we find
\begin{equation}
    \mathcal C^{(1)}_r\ket{\phi_{r_1\cdots r_\ell}}=\left(\prod_{t=1}^\ell NT_{rr_t}\right)\frac{\Upsilon_\ell}{N^\ell}\ket{\phi_{r_1\cdots r_\ell}}
\end{equation}
At this point, we specialise to the exponentially decaying form of $T_{rr'}$ in Eq.~\eqref{eq:cnn_exp_filter_form}. With that form, we get
\begin{equation} \label{eq:cnn_one_pos_kernel}
    \mathcal C_r^{(1)}\ket{\phi_{r_1\cdots r_\ell}}=[\tanh(1/2w)]^\ell \Upsilon_\ell\prod_{t=1}^\ell e^{-|r-r_t|/w}\ket{\phi_{r_1\cdots r_\ell}},
\end{equation}
and the eigenvalue under the full kernel $\mathcal C^{(1)}=\sum_r \mathcal C_r^{(1)}$ is just the sum of these eigenvalues over all $r$. For example, for a two-spin term, doing the sum gives 
\begin{equation}
\begin{split}
    &\braket{\phi_{r_1r_2}|\mathcal C^{(1)}|\phi_{r_1r_2}}=\\
    &~~=\Upsilon_2[\tanh(1/2w)]^2\left[|r_1-r_2|+\coth(1/w)\right] e^{-|r_1-r_2|/w},
\end{split}
\end{equation}
decaying exponentially with the distance $|r_1-r_2|$. While the single-layer kernel matches the form in Eq.~\eqref{eq:cnn_rates} for two-spin terms up to a scale, it under-estimates the eigenvalue for higher-order terms. For example, the set of spins $S=(r_1,r_1+1,r_2,r_2+1)$ would be given an eigenvalue $\sim e^{-2|r_1-r_2|/w}$ under $\mathcal C^{(1)}$ (follows from Eq.~\eqref{eq:cnn_one_pos_kernel}) rather than the $\sim e^{-|r_1-r_2|/w}$ expected from Eq.~\eqref{eq:cnn_rates}. In essence, separated clusters of multiple spins are penalised by a large power of the separation in $\mathcal C^{(1)}$ as we need to contract over the gap multiple times. But this changes as more layers are introduced -- in the example above, the pair at $r_1,r_1+1$ together activate the neurons $h_{r_1}^{(1)}$ in the first layer, and then $r_2,r_2+1$ activate $h_{r_2}^{(1)}$, so that the second layer contracts over the gap only once and gives $\sim e^{-|r_1-r_2|/w}\sim e^{-|\text{span}|/w}$. The NTK includes contributions from all layers, including a term proportional to $\mathcal C^{(D)}$ and thus, for enough layers (number of layers $\sim$ number of disjoint clusters $\sim$ pert. order $\sim$ $\log\tau$), we should expect the form in Eq.~\eqref{eq:cnn_rates} to hold up well.

\subsection{Lazy CNN dynamics at large $C$}
The mapping to an MLP in Eq.~\eqref{eq:cnn_to_mlp_map} in fact gives us more than just the rough eigenspectrum -- following the line of reasoning in Sec.~\ref{sub:mlp_ntk}, it can again be shown that at large width $C$, the rate of change of the network output is $\frac{df_\theta(s)}{d\tau}\sim\mathcal \mathcal O(1)$, but that the kernel changes as $\frac{d\mathcal C^{(1)}}{d\tau}\sim \mathcal{O}(1/C)$. The argument, here presented for the first layer activation kernel $\mathcal C^{(1)}$, holds more generally also for kernels of activations in later layers, for kernels of gradients and crucially for the NTK itself, as long as the depth $D$ remains small relative to the width $C$ \cite{yang_tensor_2020}. Exactly as in the MLP case, large width $C$ gives a separation of timescales between when the network learns and when the kernel moves, justifying that there exists a limit where the picture of lazy dynamics holds.

\section{Generalisation to more physical models} \label{app:general_stoquastic}
In this appendix, we comment on how our results may be generalised to a larger class of Hamiltonians. We first present a general framework to organise problems which are stoquastic, i.e. for which we know a basis where the ground state can be chosen positive-real, and then we consider one class of problems with complex ground states that can still be understood with our methods.

\subsection{A general stoquastic recipe}

We consider $N$ spin-$\tfrac12$ degrees of freedom, with Hilbert space $\mathcal H$ of dimension $\dim \mathcal H\leq 2^N$, spanned by a subset of the
computational basis $\{|s\rangle\}$, $s\in\{\pm1\}^N$, of $ Z$ eigenstates. Without symmetry, $\dim \mathcal H=2^N$, but a $U(1)$ symmetry may allow us to focus only on a subspace of $\ket s$ with $\sum_{i=1}^Ns_i=0$. Our goal is to
approximate the ground state $|\Psi_\text{GS}\rangle=\sum_s\Psi_\text{GS}(s)|s\rangle$ of a Hamiltonian $H$. For stoquastic (sign-free) Hamiltonians, i.e. those whose
off-diagonal matrix elements in this basis are non-positive, $\langle s| H|s'\rangle\le 0$ for all $s\neq s'$, the Perron--Frobenius theorem states that the ground state can be chosen with real, non-negative amplitudes, $\Psi_\text{GS}(s)\ge 0$.

In this basis, any stoquastic Hamiltonian $ H$ may be decomposed as $ H =  H^{(0)}+ V$, where $ H^{(0)}$ is a stoquastic Hamiltonian with a uniform ground state $\ket{\psi_\text{GS}^{(0)}}=\sum_s \frac{1}{\sqrt{\dim\mathcal H}}\ket{s}$ (for all $\ket s$ in the relevant symmetry sector), and $ V$ is diagonal, $\braket{s| V|s'}=0$ for all $s\neq s'$. Such a decomposition preserves the locality properties of $ H$, and allows us to define the family of Hamiltonians
\begin{equation} \label{eq:general_family_of_ham}
     H_\lambda =  H^{(0)} + \lambda  V.
\end{equation}
This family may be defined for any stoquastic Hamiltonian, and we focus on two canonical examples: the transverse field (quantum) Ising model (TFIM) and the Heisenberg model. For the TFIM, $ H = -J\sum_{\langle ij\rangle} Z_iZ_j-\sum_i X_i$, we can read off $ H^{(0)}=-\sum_i X_i$ and $ V = -J\sum_{\langle ij\rangle}Z_iZ_j$, meaning that Eq.~\eqref{eq:general_family_of_ham} leads to
\begin{equation} \label{eq:tfim_family}
     H_\lambda^\text{TFIM}=-\sum_i X_i -\lambda \sum_{\langle ij\rangle}Z_iZ_j,
\end{equation}
where we have absorbed a factor of $J$ into the definition of $\lambda$. At $\lambda\ll1$, the TFIM is in the paramagnetic phase, and for $\lambda\gg1$ it is in the ordered, ferromagnetic phase, with a critical transition between the two. In the case of the Heisenberg antiferromagnet, the problem is sign-free on a bipartite lattice in the Marshall basis, where  $ H=\sum_{\langle ij \rangle} (Z_iZ_j-X_iX_j-Y_iY_j)$. In this case, taking $ H^{(0)}=-\sum_{\langle ij\rangle}(Z_iZ_j+X_iX_j+Y_iY_j)$ and $ V = 2\sum_{\langle ij\rangle}Z_iZ_j$ allows us to define the family
\begin{equation} \label{eq:xxz_family}
     H^\text{XXZ}_\lambda = -\sum_{\langle ij\rangle}\left[X_iX_j+Y_iY_j+(1-2\lambda)Z_iZ_j\right],
\end{equation}
which is the XXZ model at generic $\lambda$, but reduces to the Heisenberg antiferromagnet at $\lambda=1$ by design, and at $\lambda=0$ it is the Heisenberg ferromagnet, with the ground state in the $ S_z=\sum _iZ_i=0$ symmetry sector having equal amplitude on all allowed configurations.

Following our protocol in the main text, we always initialise the neural network to parameters $\theta_0$ with $f_{\theta_0}(s)=0~~\forall s$, which essentially means that initially $\ket{\psi_\theta}=\sum_{s}\ket {s}$ (summing over allowed configurations), solving the $\lambda=0$ problem. In any case where $H^{(0)}$ is gapped, $H_\lambda$ up to a finite $\lambda$ may be treated with a perturbative expansion around that point, entirely as in our TFIM example, and we may expect power-law convergence to the ground state.

Of course in cases where $H^{(0)}$ is gapped, but $\lambda>\lambda_c$, the target $H_\lambda$ may be in a different phase, prohibiting any convergent perturbative expansion around $H^{(0)}$, or if $H^{(0)}$ is gapless, $\lambda_c=0$. But we note that the existence of this perturbative expansion is a sufficient, but not a necessary condition for power-law convergence, as exemplified by the power-law behaviour of the Ising ferromagnet derived in Appendix~\ref{app:fm_powerlaw}.

The form of a stoquastic target already covers a wide class of Hamiltonians, including topological order (various versions of the toric code, its perturbations and extensions), symmetry-protected topological order, some 1d integrable models beyond the TFIM, and many more.

\subsection{Beyond sign-free Hamiltonians} \label{app:signfulham}
The perturbative regime, $H_\lambda = H^{(0)}+\lambda V$, can in fact be extended to Hamiltonians where $V$ is not stoquastic. The general recipe is to keep a neural network $f_\theta(s)$ which predicts $\log |\braket{s|\psi_0}|$, but we additionally introduce a second network, $g_\theta(s)$, which predicts the phase of the wavefunction. In particular, Eq.~\eqref{eq:nn_to_state} is replaced by
\begin{equation}
    \ket{\psi_\theta}=\sum_{s\in\{\pm1\}^N}\exp[f_\theta(s)+ig_\theta(s)]\ket{s}.
\end{equation}
The amplitude and phase come from separate networks, but we may take both to be of the same form, and linearise the networks so that the amplitude and phase are learned separately via identical kernels $K(s,s')$. The learning of $f_\theta(s)=\log|\braket{s|\psi}|$ proceeds as in the stoquastic case, but the analysis of how $g_\theta(s)$ is learned is subtle. Due to the branch choice ambiguity of the logarithm, two different sets of parameters $\theta$ and $\tilde\theta$ can represent the exact same state, if $f_{\tilde\theta}(s)=f_\theta(s)$ and 
\begin{equation} \label{eq:branch_choice_change}
    g_{\tilde\theta}(s)=g_\theta(s)+2\pi n(s),~~ n(s)\in\mathbb Z~\forall s \rightarrow \ket{\psi_\theta}=\ket{\psi_{\tilde\theta}}.
\end{equation}
While the parameters $\theta$ and $\tilde\theta$ may represent the same state, it is natural to expect that one set is learned more easily than another. A trained neural network can be expected to choose an (approximate) representation of the ground state which is easily learnable, and statements about how a neural network learns the phase structure in the present formulation are thus tied to a branch choice. While one could in principle search through many possible branch choices, there are $2^N$ branch choices to be made and this quickly becomes impractical even for small systems. 

One class of problems where one is able to progress regardless is that where the ground state may be described as a perturbation of a known state. This perturbative expansion then reveals a branch choice in which we may describe the learning dynamics analogously to the expansions done for stoquastic Hamiltonians. Consider the example
\begin{equation}
\begin{split} \label{eq:ham_with_sign}
    H&=-\sum_i X_i -J\sum_i\left[Z_iZ_{i+1}+A_iA_{i+2}\right],\\
    A_i&=\cos\varphi~Z_i +\sin\varphi~Y_i,
\end{split}
\end{equation}
which is not sign-free for general $\varphi$. We focus on $\varphi=\pi/6$ and consider a perturbative expansion in small $J$. Expanding the logarithm of the ground state amplitude exactly as in Eq.~\eqref{eq:ising_expansion_form}, but with the coefficients $c_{i_1\cdots i_\ell}$ complex, it is possible to develop a perturbative series which makes a prediction that \cite{datta2003expansionsquasiparticlestatesspin}
\begin{equation} \label{eq:complex_pert_theory}
    |c_{i_1\cdots i_\ell}|\lesssim J^{|i_1-i_\ell|/2+\ell/2-1}.
\end{equation}
Note that changing the branch choice in Eq.~\eqref{eq:branch_choice_change} non-trivially affects these coefficients -- for $n_{i_1\cdots i_\ell}=2^{-N}\sum_ss_{i_1}\cdots s_{i_\ell}{n(s)}$ the Walsh-Hadamard transform of $n(s)$, we shift $c_{i_1\cdots i_\ell}\rightarrow c_{i_1\cdots i_\ell}+2\pi i n_{i_1\cdots i_\ell}$. For large orders, the typical shift $n_{i_1\cdots i_\ell}$ may be much larger than the value in Eq.~\eqref{eq:complex_pert_theory}. But the presence of the perturbative expansion guarantees the existence of a ``perturbative'' branch choice for which Eq.~\eqref{eq:complex_pert_theory} holds, and following the perturbative expansion allows us to recover this branch choice in practice. With this, we may continue exactly as for the stoquastic problem, yielding a power-law expectation $E(\tau)-E_0\sim \tau^{-\beta}$ with a task exponent $\beta \propto \log J_0/J$. We stress that in this case, unlike for stoquastic Hamiltonians, the knowledge of the ground state amplitudes $\braket{s|\psi}$ does not immediately allow us to estimate the coefficients in Eq.~\eqref{eq:complex_pert_theory}, meaning that we cannot gauge the difficulty of the learning task, unless we know of a clever branch choice, such as the perturbative expansion where $\log\braket{s|\psi}$ itself can be defined in a convenient way \cite{datta2003expansionsquasiparticlestatesspin}. But note that the inability to choose the right branch is merely a limitation of our method for studying the convergence of NQS and not an obstacle to learning itself (although other sign-related obstacles may exist). 
\begin{figure*}
    \centering
    \includegraphics[width=\linewidth]{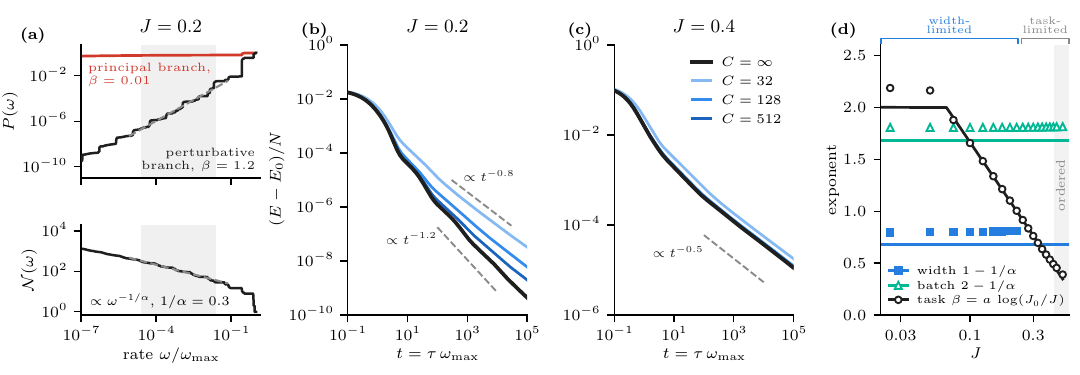}
    \caption{Lazy learning of the ground state of Eq.~\eqref{eq:ham_with_sign} with a non-trivial sign structure. (a) shows the power-spectrum for $J=0.2$, both making the branch choices suggested by the perturbative expansion, and taking the principal branch $|g_\theta(s)|\leq\pi$. The two predict different learning exponents $\beta$. In (b), we observe that the true lazy learning dynamics agree with the faster, perturbative prediction rather than the principal one. It can be confirmed that the lazy network learns exactly the same branch as the perturbative expansion suggests for all configurations $s$. For easy tasks, the finite width is a limitation, but in (c) we observe that for larger $J$ the limitation is task-related. The three exponents (width, batch and task) are plotted as a function of $J$ in (d), and the values are compared with expectations based on the kernel for the width and batch. The task line $\beta$ is fitted to be linear in $\log 1/J$, with the same rough limit at very small $J$ as the TFIM case. The full data used in (d) is shown in Fig.~\ref{fig:signful_ntk_fullfits}.}
    \label{fig:pert_theory_with_sign}
\end{figure*}

We analyse kernel learning of the ground state of Eq.~\eqref{eq:ham_with_sign}. In Fig.~\ref{fig:pert_theory_with_sign}(a), we plot the power spectrum $P(\omega)$ and the shape of the kernel $\mathcal N(\omega)$ at $J=0.2$, and both closely resemble the TFIM forms in Fig.~\ref{fig:ising_chain_ntk}, as long as we take the complex logarithm branch inferred from perturbation theory. Taking the principal branch, $|g_\theta(s)|\leq\pi~~\forall s$, however, suggests a different result in which the task appears very difficult. In Fig.~\ref{fig:pert_theory_with_sign}(b), we observe that the infinite-width slope agrees with the slope inferred based on the perturbative branch rather than the principal one and in Fig.~\ref{fig:pert_theory_with_sign}(b,c,d) we show that the training phenomenology of this problem (the competition between task- and width-dominated regimes) closely resembles that of the sign-free Ising paramagnet in Fig.~\ref{fig:ising_chain_ntk}. The presence of a non-trivial sign structure in the Hamiltonian is thus not a limitation for the applicability of the ideas in this work, provided that the nature of the sign structure is well-understood.

More generally, we expect the neural network to make the branch choice in Eq.~\eqref{eq:branch_choice_change} that is least difficult to represent. In special cases, such as the present perturbative setting, we are able to find a branch choice in which the problem appears to be simple, but as in the stoquastic case, this is a sufficient, and not a necessary condition for a neural scaling law. Finding more non-stoquastic scenarios where the learning dynamics can be understood beyond the perturbative regime is a priority for future work in understanding NQS.

\section{The NTK can capture a critical point} \label{app:annni}

\subsection{Axial next-nearest neighbour Ising model}
We consider the axial next-nearest neighbour Ising model (ANNNI):
\begin{equation} \label{eq:annni_ham}
    H=-\sum_{i=1}^N X_i - J\sum_{i=1}^{N-1} Z_iZ_{i+1} +\frac J2\sum_{i=1}^{N-2} Z_iZ_{i+2}
\end{equation}
It is the standard TFIM, enhanced by a next-nearest neighbour term which acts against the nearest-neighbour one. With the parametrisation of Eq.~\eqref{eq:annni_ham}, this frustration prevents the model from ordering at any finite coupling $J$, and in fact as $J\rightarrow\infty$, the model becomes critical. This Hamiltonian is of the general form Eq.~\eqref{eq:general_family_of_ham} with $H^{(0)}=-\sum_i X_i$, and no phase transition at any $J>0$, so the perturbative series in $J$, once resummed, reaches every finite coupling. This allows us to explore a large set of strongly correlated states, still formally within the perturbative regime.

\begin{figure*}
    \centering
    \includegraphics[width=\linewidth]{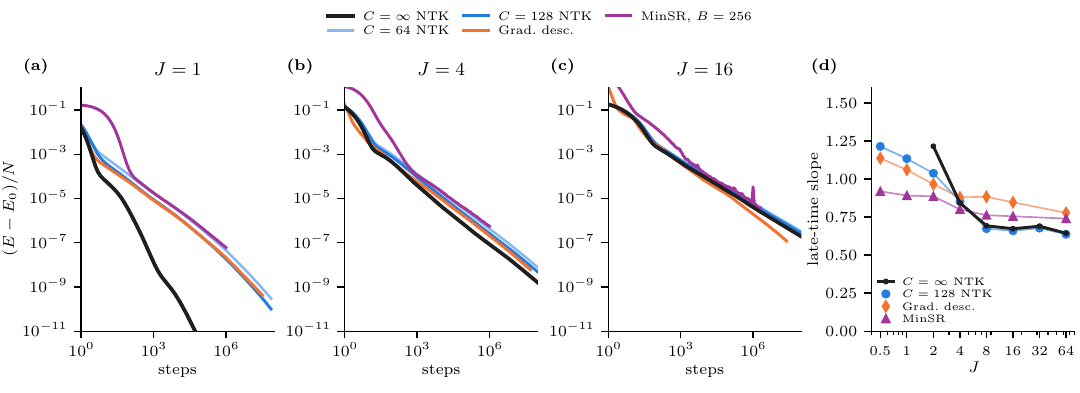}
    \caption{Learning dynamics of a CNN (with a power-law convolutional filter) on the ground state of the ANNNI model, Eq.~\eqref{eq:annni_ham}, which is paramagnetic for any finite $J$ and becomes critical as $J\rightarrow\infty$. We plot the learning dynamics (a) where the task is easy and the bottleneck is the finite network width, (b) at the crossover towards a harder task and (c) where the task is difficult, and a true network learns non-trivial features which help it outperform the frozen approximation. In (d), we track how the various late-time exponents vary with the coupling $J$. The full training dynamics and fit windows used in (d) are plotted in Fig.~\ref{fig:anni_fig_full}.}
    \label{fig:anni_main_fig}
\end{figure*}

In Fig.~\ref{fig:anni_main_fig}, we show numerical results for CNNs trained on this model. We adjust the convolutional filter $T_{rr'}$ from the exponential form $T_{rr'}\propto e^{-|r-r'|/w}$ used in the TFIM to a power-law filter $T_{rr'}\propto 1/(w^2+|r-r'|^2)$ with $w=1$. The rough training phase diagram resembles that of the TFIM -- for very easy tasks at small $J$, the network is width-limited and no significant difference between the frozen and feature-learning networks is observed. As the task gets harder (larger $J$), the difficulty of the task becomes the main limitation for the NTK training dynamics, and around the same point, the true network starts to outperform the lazy one at late times, i.e. the network learns non-trivial features.
\subsection{Critical behaviour}
\begin{figure}
    \centering
    \includegraphics[width=\linewidth]{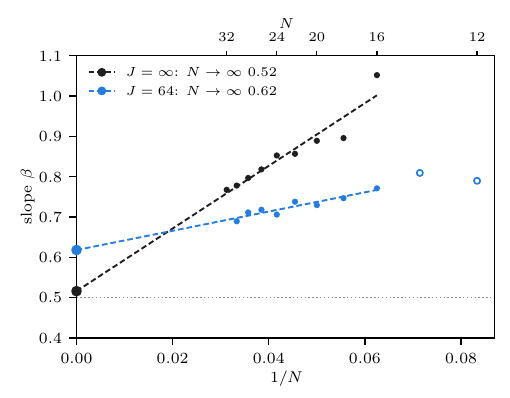}
    \caption{Late-time ($10^2$--$10^6$ updates) slope of the infinite-width NTK network for the ANNNI chain at large $J$. For large but finite $J=64$, where the chain is gapped, but appears quasi-critical for small systems, we limit towards $\beta\sim0.6$ for large systems, but crucially even the true critical $J=\infty$ model (within a constrained Hilbert space) is being learned at a rate which extrapolates to $\beta\sim0.5$ at criticality -- the NTK is thus capable of learning critical distributions with a power-law convergence.}
    \label{fig:anni_critical}
\end{figure}
It is interesting to consider the critical point $J\rightarrow\infty$, which constrains the effective Hilbert space to configurations of finite potential energy relative to the classical energy minimum $-NJ/2$, which is obtained e.g. with a spin-polarised configuration. It may be shown that a single domain wall, which breaks one NN bond and fixes two NNN ones, gives $\Delta E=2J-2\times 2J/2=0$. By contrast, a single spin-flip breaks two NN bonds and fixes two NNN, giving $\Delta E=2\times 2J-2\times 2J/2=2J\rightarrow\infty$, making it energetically forbidden. Thus the allowed low-energy subspace is a gas of domain walls, where no two domain walls can sit on neighbouring bonds, as that would lead to an isolated spin flip. The $X_i$ terms allow these domain walls to move, and we are led to a critical hard-rod gas of domain walls.

At large but finite $J$, configurations outside this constrained subspace retain a small amplitude: each isolated spin-flip suppresses the amplitude by a factor $\sim1/(2J)$, i.e.\ lowers $\log\braket{s|\psi_0}$ by $\sim\log 2J$. In the spin variables this is a local Jastrow factor, built from the terms $s_is_{i+1}$ and $s_is_{i+2}$, which the network learns early in training. The slow part of the learning problem is therefore to learn $\psi_\infty$, the ground state within the constrained subspace. This state is critical, yet unlike the critical Ising chain (Appendix~\ref{app:finite-size-scaling}) it can be learned with power-law convergence, and the reason is that it is a free boson.

The hard-rod gas is a Luttinger liquid of domain walls~\cite{giamarchi2004,rieger1996annni}: at long wavelengths it is described by the $c=1$ free compact boson, with Luttinger parameter $K=(1-\rho)^2\approx0.5$ at the wall density $\rho\approx0.3$ per bond. It is gapless, with power-law correlations and no small parameter. However, a free boson is Gaussian: its ground-state wave functional is the exponential of a quadratic form in the boson field, whose gradient is the wall density. In terms of the domain walls, $\log\psi$ is therefore a sum of pairwise (logarithmic) interactions, with no connected terms involving three or more walls at long distances. The critical Ising chain ($c=1/2$) has no such form: there the transverse field creates and annihilates pairs of walls, the amplitudes are Pfaffians, and $\log\psi$ contains connected terms with any number of walls.

For the hard-rod gas, the two-body form is in fact exact on the lattice. Let $x_k$ denote the number of unbroken bonds to the left of the $k$-th domain wall. The exclusion of walls on neighbouring bonds then becomes Pauli exclusion, $1\leq x_1<\cdots<x_n\leq N'$ with $N'=N-2-n$, and the $X_i$ terms move a single $x_k$ by $\pm1$. The $n$ walls, whose number is conserved, are thus free fermions hopping on an open chain of $N'$ sites~\cite{rieger1996annni}, and their ground state is the Slater determinant of the $n$ lowest sine orbitals, $\det[\sin(q\vartheta_k)]_{k,q=1}^n$ with $\vartheta_k=\pi x_k/(N'+1)$. Since $\sin(q\vartheta)=\sin\vartheta\,U_{q-1}(\cos\vartheta)$, with $U_{q-1}$ a Chebyshev polynomial of degree $q-1$, the determinant reduces to a Vandermonde determinant,
\begin{equation} \label{eq:annni_vandermonde}
    \psi_\infty\propto\prod_{k}\sin\vartheta_k\prod_{k<l}\left(\cos\vartheta_k-\cos\vartheta_l\right),
\end{equation}
which is positive for ordered walls and agrees with the exact ground state at large $J$ up to $\mathcal O(1/J)$ corrections. Away from the ends of the chain, $\log\psi_\infty\simeq\sum_{k<l}\log(x_l-x_k)$ up to a constant.

The network, however, sees spins rather than walls. With $d_b=(1-s_bs_{b+1})/2$ marking a wall on bond $b$, two walls on bonds $b<b'$, with $R=b'-b-1$ bonds between them of which $m$ carry walls, have $x_l-x_k=R-m$. Expanding in the fluctuation $\delta m=\sum_{b<e<b'}(d_e-\rho)$ of the number of walls between them, we find
\begin{equation} \label{eq:annni_logpsi_spins}
    \log\psi_\infty\simeq\sum_{b<b'}d_bd_{b'}\left[\log\big((1-\rho)R\big)-\sum_{j\geq1}\frac1j\left(\frac{\delta m}{(1-\rho)R}\right)^j\right].
\end{equation}
The first term contains the Walsh mode $s_bs_{b+1}s_{b'}s_{b'+1}$, a pair of two-spin clusters, at every separation. The $j$-th term multiplies it by $j$ further clusters $d_e-\rho$ between the two, giving shapes of $j+2$ two-spin clusters whose coefficients fall as $R^{-j}$ with the outer span $R$, independently of where the inner clusters sit. Rather than requiring a number of Walsh modes that grows exponentially with the span, the target is thus organised by the number of clusters, with each additional cluster costing a power of $1/R$.

These terms are also small in the VMC metric. The quadratic loss, Eq.~\eqref{eq:supervised_loss_approx}, sees the residual only through its changes under single spin-flips (Appendix~\ref{app:fm_powerlaw}), and on the constrained subspace a spin-flip moves a single wall by one bond. A move of an inner wall leaves $R-m$, and with it every term of Eq.~\eqref{eq:annni_logpsi_spins}, unchanged, while a move of an end wall changes the $j$-th term by $\sim R^{-(j+1)}$. A shape with $j$ inner clusters thus carries a VMC weight of at most $\sim R^{-2(j+1)}$, i.e.\ $R^{-(\ell-2)}$ for its $\ell=2j+4$ spins, and there are $\sim R^{j}$ such shapes at span $R$. For the pairs ($j=0$) the weight is smaller still: for a given wall, the changes from partners on its left and on its right cancel on average, leaving only density fluctuations on scales beyond $R$, which a Luttinger liquid suppresses (its static structure factor vanishes as $S(q)\propto|q|$). The pairs beyond separation $R$ therefore carry a loss $\propto R^{-2}$.

The key is again the similarity in shape between the target and the NTK rates: for the paramagnetic Ising chain, both the coefficients, Eq.~\eqref{eq:1d_ising_perturbation_series}, and the rates, Eq.~\eqref{eq:cnn_rates}, decay exponentially with the span, whereas here both decay as powers of it. With the power-law filter and at least two hidden layers, each separation between consecutive clusters costs a single filter factor (Appendix~\ref{app:cnn_ntk}), and the NTK rate of a shape with $j+1$ separations $r_i$ is $\omega\approx C_j\prod_{i=1}^{j+1}r_i^{-p}$, with $p\approx2$. The slowest shapes at a given span $R$ are the evenly spaced ones, with $\omega\sim R^{-p(j+1)}$. By training time $\tau$, a family with $j$ inner clusters is therefore learned up to $R_*\sim\tau^{1/(p(j+1))}$, leaving a loss $\sum_{R>R_*}R^{j}R^{-2(j+1)}\sim R_*^{-(j+1)}\sim\tau^{-1/p}$, independently of $j$: the additional powers of $1/R$ in the weights exactly compensate the additional filter factors, so that no family of shapes breaks the power law. The pairs, with their faster-decaying weights, give $\tau^{-2/p}$, so we expect an exponent between $1/p\approx1/2$ and $2/p\approx1$, depending on how much weight the shapes with inner clusters carry at long range. An exponential filter would instead give only $E\sim1/\log^2\tau$, and at the Ising critical point, where no single family of shapes carries the loss, a power-law filter alone is not expected to help. These estimates treat the shapes as modes orthogonal in the VMC metric, which the Walsh modes of the network are only approximately. The exact infinite-width flows in Fig.~\ref{fig:anni_critical} nonetheless confirm the power law, with an exponent extrapolating to $\beta\approx0.5$.

\section{Additional data}
For completeness of exposition, this appendix provides the exact data and fits used in the main text and appendices.

\begin{figure*}
    \centering
    \includegraphics[width=\linewidth]{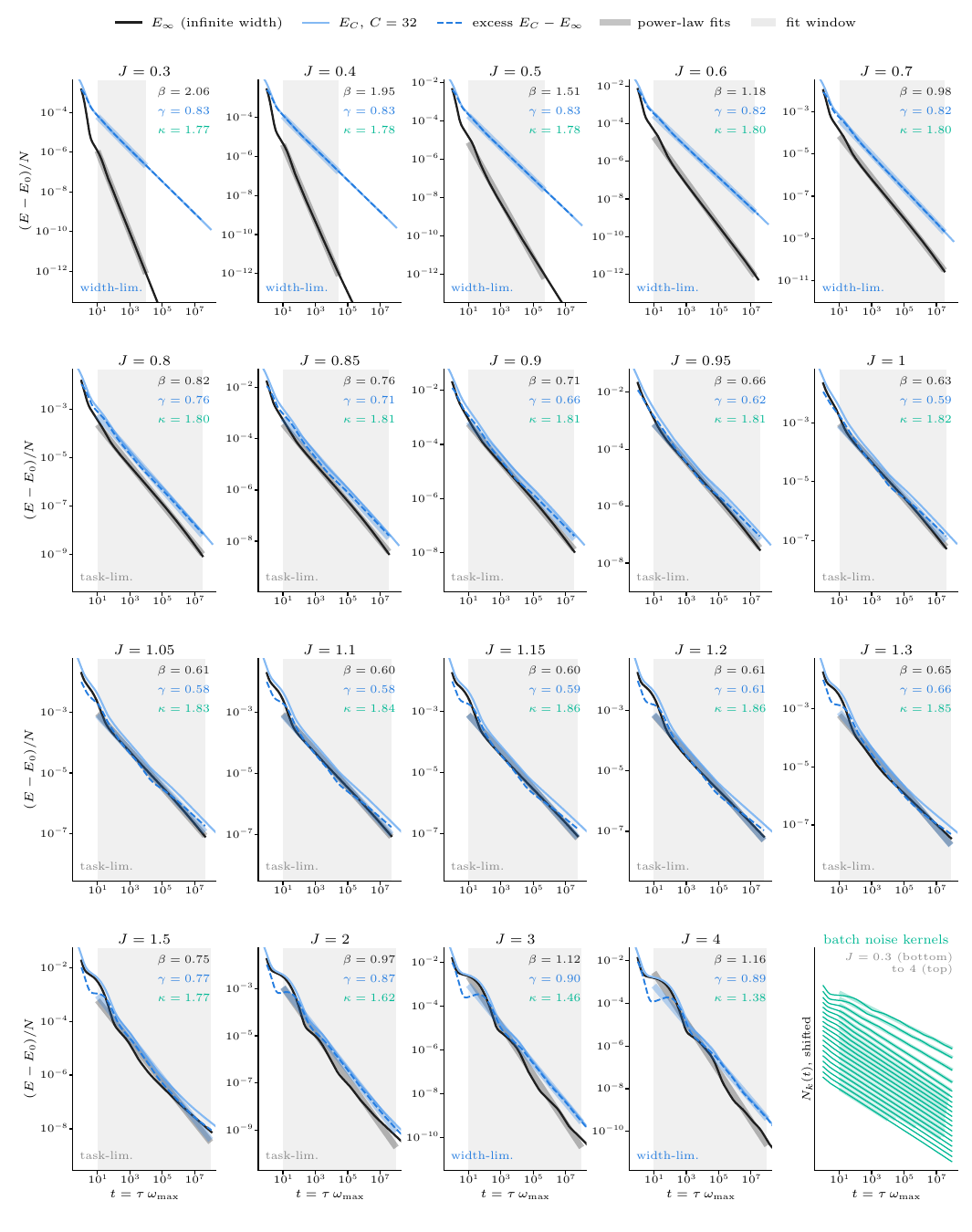}
    \caption{The complete evolutions used in Fig.~\ref{fig:ising_chain_ntk}(d). Bottom right: the batch noise kernel $N_k(t)$, the response of the energy error to the sampling noise of a single configuration, $E_{\rm SGD}-E_{\rm GD}=B^{-1}\int_0^t S(t')N_k(t-t')\,dt'$, for every coupling (shifted vertically, $J = 0.3$ at the bottom), where $S(t')$ is the kick received from sub-sampling. Here, $\gamma$ is the fitted width exponent. The late-time slope of $N_k(t)\sim t^{-\kappa}$ determines the batch exponent $\kappa$, expected to be $\kappa\sim 2-1/\alpha$.}
    \label{fig:ising_ntk_fullfuts}
\end{figure*}

\begin{figure*}
    \centering
    \includegraphics[width=\linewidth]{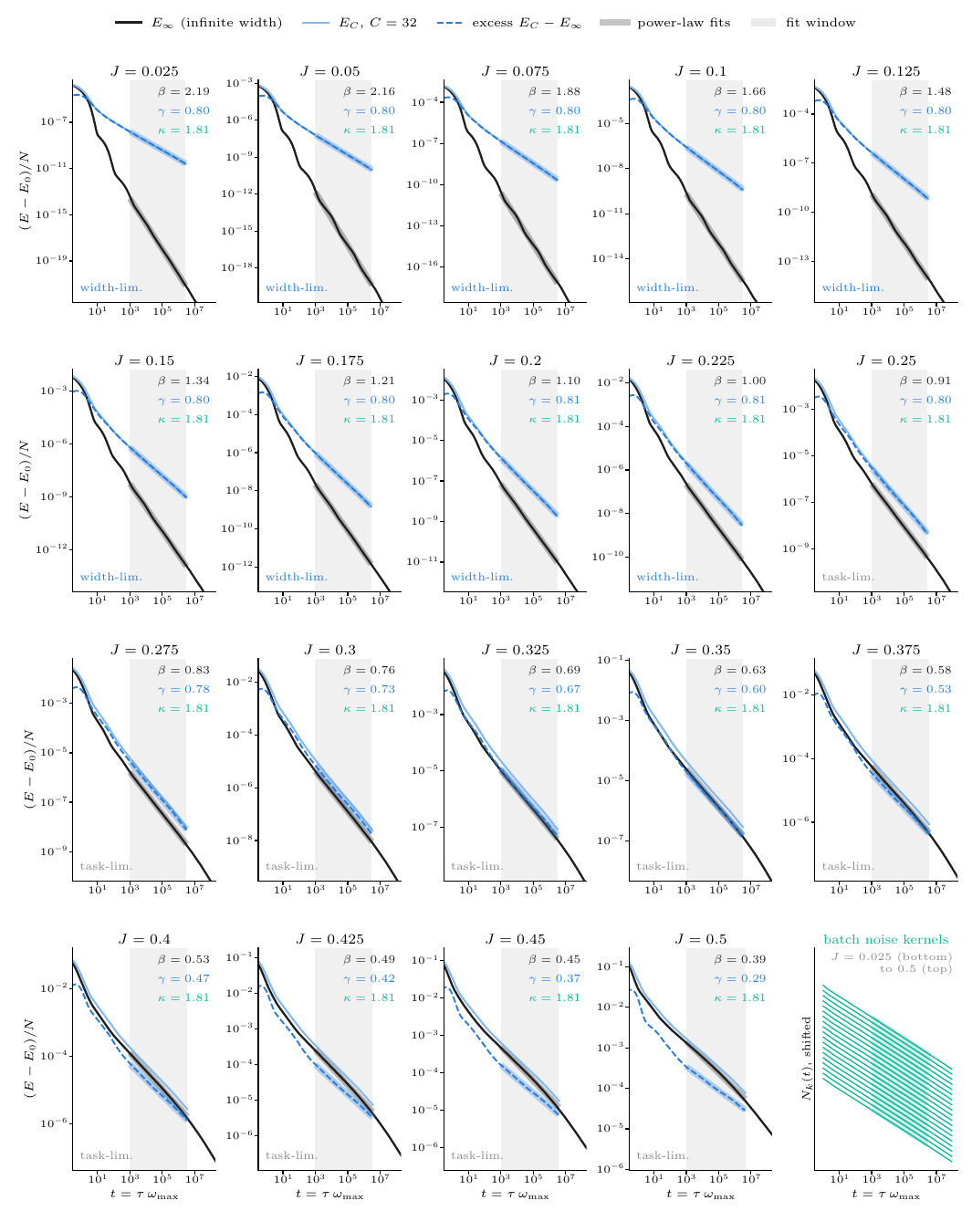}
    \caption{The full data on the non-stoquastic model Eq.~\eqref{eq:ham_with_sign}, used to produce Fig.~\ref{fig:pert_theory_with_sign}. The bottom-right is as in Fig.~\ref{fig:ising_ntk_fullfuts}.}
    \label{fig:signful_ntk_fullfits}
\end{figure*}

\begin{figure*}
    \centering
    \includegraphics[width=\linewidth]{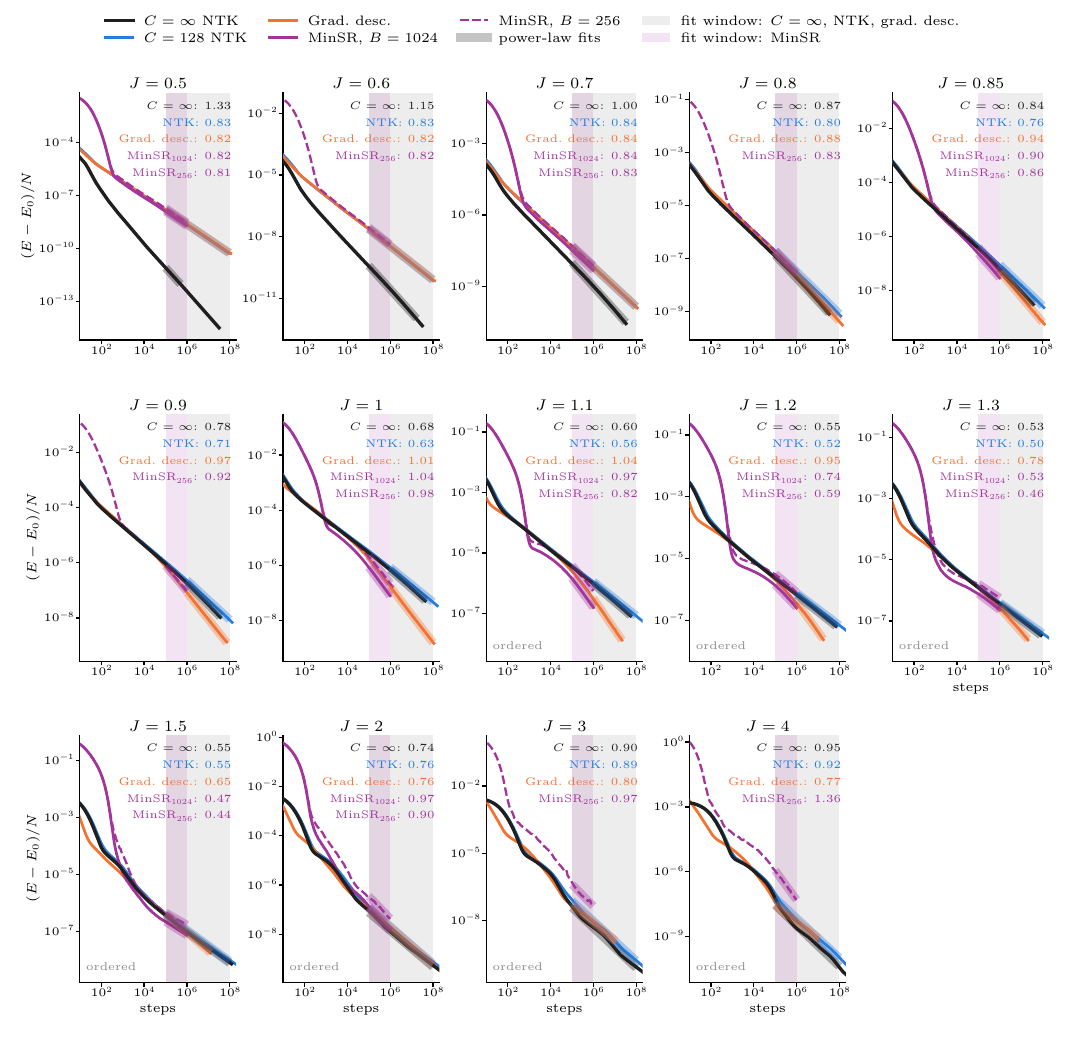}
    \caption{The complete evolutions used in Fig.~\ref{fig:ising_kernel_and_network}(d), with the fit regions marked. The NTK and trained network curves are computed with exact gradient descent, which allows for the use of fast integrators, while the stochastic nature of SR makes longer runs impractical. The hyper-parameters of the optimisers (step size, SR regulariser $\lambda$, batch size) were not tuned, so the values reached after a given number of steps should not be compared -- these results should not be taken as an indication that SR offers no benefit over SGD, but rather simply that the power of the late-time power-law decay is similar to that of SGD.}
    \label{fig:ising_networks_full}
\end{figure*}

\begin{figure*}
    \centering
    \includegraphics[width=\linewidth]{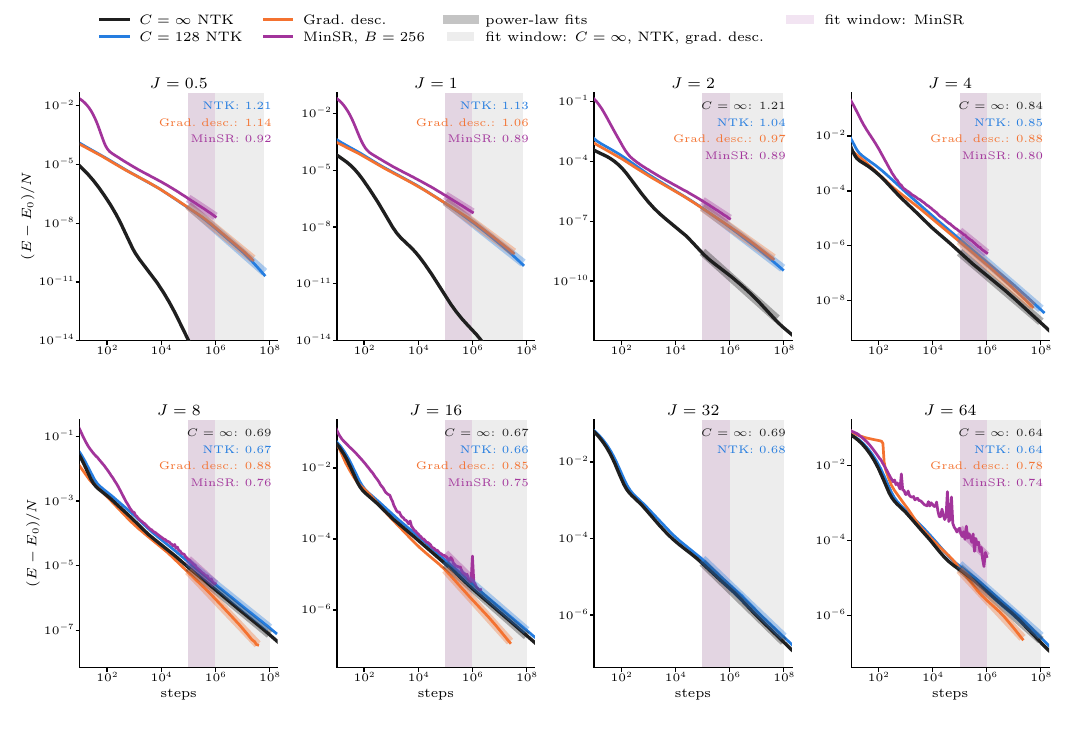}
    \caption{The complete training evolutions on the ANNNI chain used in Fig.~\ref{fig:anni_main_fig}(d).}
    \label{fig:anni_fig_full}
\end{figure*}

The plots presented are as follows: Fig.~\ref{fig:ising_ntk_fullfuts} displays the complete Ising NTK data of Fig.~\ref{fig:ising_chain_ntk} from the main text (Sec.~\ref{sub:ising_ntk_numerics}), and Fig.~\ref{fig:signful_ntk_fullfits} displays the complete non-stoquastic NTK data from Fig.~\ref{fig:pert_theory_with_sign} (Appendix~\ref{app:signfulham}).  Fig.~\ref{fig:ising_networks_full} displays the full trained-network data for the Ising problem, Fig.~\ref{fig:ising_kernel_and_network} of the main text (Sec.~\ref{sect:real_networks}). Finally, Fig.~\ref{fig:anni_fig_full} displays data for fully trained networks on the ANNNI chain, Fig.~\ref{fig:anni_main_fig} (Appendix~\ref{app:annni}). 

\end{document}